\documentclass[fleqn,usenatbib]{mnras}
\usepackage{fontspec}
\usepackage{unicode-math}
\DeclareRobustCommand{\VAN}[3]{#2}
\let\VANthebibliography\thebibliography
\def\thebibliography{\DeclareRobustCommand{\VAN}[3]{##3}\VANthebibliography}

\usepackage{dblfloatfix}
\usepackage{graphicx}
\usepackage{amsmath}
\usepackage{fancyhdr}
\usepackage{bm}
\usepackage{booktabs}

\usepackage{subfiles}

\newcommand{\orcid}[1]{\href{https://orcid.org/#1}{\includegraphics[scale=0.05]{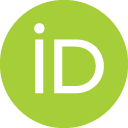}}}

\title[On growing SMBHs in a resolved ISM]{On growing massive black holes in VESTRAL: insights from high-\textit{z} galaxy formation simulations with a resolved interstellar medium}

\author[S. Kurinchi-Vendhan et al.]
{Shalini Kurinchi-Vendhan,$^{\orcid{0009-0007-8974-9016} \: 1}$ \thanks{skurinch@andrew.cmu.edu}
Annalisa Pillepich,$^{\orcid{0000-0003-1065-9274} \: 2}$
Dylan Nelson,$^{\orcid{0000-0001-8421-5890} \: 3}$ 
Matthew C. Smith,$^{\orcid{0000-0002-9849-877X} \: 4}$ \newauthor
Kiara Jacob,$^{3}$
Simon C.~O.\ Glover,$^{\orcid{0000-0001-6708-1317} \: 3}$
Ralf Klessen,$^{\orcid{0000-0002-0560-3172} \: 3}$ 
and Tiziana Di Matteo$^{\orcid{0000-0002-6462-5734} \: 1}$ 
\\ \\
$^{1}$McWilliams Center for Cosmology and Astrophysics, Carnegie Mellon University, Pittsburgh 15213, United States of America \\
$^{2}$Max-Planck-Institut für Astronomie, Königstuhl 17, Heidelberg D-69117, Baden-Württemberg, Germany \\
$^{3}$Universität Heidelberg, Zentrum für Astronomie, Institut für Theoretische Astrophysik, 69120 Heidelberg, Germany \\
$^{4}$Max-Planck-Institut für Astrophysik, Karl-Schwarzschild-Str. 1, D-85748, Garching, Germany
}

\date{}

\pubyear{\the\year{}}

\begin{document}
\label{firstpage}
\pagerange{\pageref{firstpage}--\pageref{lastpage}}
\maketitle

\vspace{-10em}
\begin{abstract}
The existence of rapidly growing supermassive black holes (SMBHs) in the early Universe challenges our understanding of black hole accretion and its interplay with the galactic environment. We present new results from the VESTRAL suite of zoom-in cosmological simulations evolved to $z \approx 5.5$, featuring a multiphase interstellar medium (ISM) down to 10~K, star-by-star stellar evolution and feedback, and intermediate mass black holes seeded at $\sim$1000 solar masses without repositioning nor prescriptions for dynamical friction. When adopting a Bondi-Hoyle-Lyttleton gas accretion model evolved self-consistently, the growth of SMBHs at early times is limited in VESTRAL: most black holes remain close to their initial seed mass. Using the resolved gaseous and stellar environments of these simulations as a framework, we test alternative seeding, positioning, and accretion models in post-processing to gain insight into the physical conditions required for rapid SMBH growth. By construction, these models neglect mergers and the evolving effects of SMBH accretion and feedback on the gas supply, and are therefore exploratory. Increasing seed masses, repositioning black holes to galaxy centers, or neglecting relative gas velocities enhances growth in only a small subset of cases. In contrast, torque-driven, accretion disk, and stellar-disruption models ``beyond'' Bondi would allow black holes to reach $M_\mathrm{BH} ~\sim 10^{7} \: \mathrm{M}_\odot$ within the first billion years in galaxies with  $M_\mathrm{stellar} \sim 10^{5} - 10^{9} \: \mathrm{M}_\odot$, with super-Eddington episodes shortly after seeding, but the outcomes depend strongly on the adopted parameters. These pathways can inform future implementations of SMBH accretion in simulations.
\end{abstract}

\begin{keywords}
galaxies: formation -- high-redshift -- ISM -- quasars: supermassive black holes
\end{keywords}


\section{Introduction}

Galaxies are complex systems in which stars form within reservoirs of gas and, for the most part, evolve in tandem with a central, supermassive black hole \citep[SMBH;][]{Kormendy_Ho_2013, McConnell_Ma_2013}. As material accretes onto SMBHs, they can release extraordinary amounts of energy and momentum, powering active galactic nuclei  \citep[AGN;][]{Bower_2006, Croton_2006, Fabian_2012} that can regulate the course of star formation in massive galaxies of the local Universe. 

Recent observations reveal massive black holes at increasingly higher redshifts, indicating that our understanding of the link between black hole growth and galaxy assembly may be incomplete \citep{Maiolino_2026, Matthee_2024, Geris_2026}, especially so given new data from the \textit{James Webb Space Telescope} \citep{Harikane_2023, Larson_2023, Chemerynska_2024, Fei_2025}. One of the most striking results is the unexpectedly large population of luminous quasars with masses of $10^{6} - 10^{8} \: \mathrm{M}_\odot$ \citep{Kocevski_2023, Akins_2025, Maiolino_2024}, along with the existence of even more massive black holes with $\gtrsim 10^{8} \: \mathrm{M}_\odot$ at $z \gtrsim 6$ \citep{Fan_2001, Fan_2006, Banados_2018, Yang_2021}, within the first billion years of cosmic history. These high redshift black holes may also be overmassive relative to their host galaxies \citep{Maiolino_2024} from the perspective of local $M_\mathrm{BH} - M_\mathrm{stellar}$ relations \citep{Reines_Volonteri_2015, Greene_2020, Zhuang_Ho_2023}, although significant uncertainties exist \citep{Rusakov_2026}. Together, these findings suggest that black hole growth in the early Universe may proceed more rapidly or through different channels than locally.

For SMBHs to grow to billions of solar masses in less than a gigayear, their evolution likely involved either ``heavy'' seeds (above $\gtrsim 10^{4} \: \mathrm{M}_\odot$) formed through direct collapse, followed by sustained accretion at the Eddington limit \citep{Begelman_2006, Greene_2020, Inayoshi_2020, Mayer_2024}, or ``light'' seeds ($\approx 10^2 - 10^4 \; \mathrm{M}_\odot$) originating from Population III stars or runaway stellar collisions \citep{Smith_2018b, Lupi_2014, Davies_2011}, which require super-Eddington accretion to reach comparable masses \citep{Zana_2026,Caleno_2026}. Observations of high redshift galaxies and quasars can infer such high Eddington ratios \citep{Farina_2022, Harikane_2023, Lai_2024}. Explaining both the rapid early growth and observed abundance of massive black holes during the epoch of reionization has therefore become a central topic in galaxy evolution. Several key questions remain open \citep[see][for a detailed review]{Alexander_2025}, including: \textit{what processes drive the rapid assembly of the first black holes? Furthermore, what is the connection between black hole growth, their host galaxies, and their environments? }

Simulations have made considerable progress in capturing SMBH growth and feedback within a cosmological context. Large-volume simulations that reproduce galaxy populations in the local Universe rely on relatively simple physical models for SMBH seeding, accretion, mergers, and feedback (e.g. Illustris -- \citealt{Sijacki_2007}; Horizon-AGN -- \citealt{Volenteri_2016}; SIMBA -- \citealt{Dave_2019}; and  IllustrisTNG -- \citealt{Weinberger_2017}). These typically include seeding $\sim 10^{4} - 10^{6} \: \mathrm{M}_\odot$ black holes in halos above a mass threshold, Bondi-like accretion prescriptions, and repositioning schemes to prevent artificial displacement from galaxy centers; some models add treatments of unresolved dynamical friction and drag forces \citep{Sijacki_2011, Dubois_2015, Tremmel_2017, Chen_2022, Ni_2022}. While large cosmological volumes are essential for studying SMBHs as a population, they lack the resolution to self-consistently model key black hole physics. Capturing the galactic environment, particularly on small scales, is crucial for understanding how gas fuels SMBH growth.

The commonly adopted Bondi accretion rate \citep{Hoyle_Lyttleton_1939, Bondi_Hoyle_1944, Bondi_1952} prescription assumes steady, spherically symmetric accretion from a homogeneous, non-rotating medium. However, these assumptions are rarely valid in realistic galactic environments, where the interstellar medium is turbulent and multiphase \citep{Bellovary_2013, Gaspari_2013, Klessen_2016}. In practice, subgrid prescriptions also govern the interstellar medium, star formation, and stellar feedback---often via effective two-phase models with an imposed temperature floor \citep{Springel_2003}---further making SMBH growth reliant on unresolved physics. Moreover, AGN feedback itself is implemented through subgrid prescriptions, which not only influence the surrounding gas but can also regulate SMBH accretion. As a result, different models lead to diverse outcomes, with a lack of consensus on SMBH properties, particularly at high-$z$ \citep{Habouzit_2022}. 

Recent simulations have begun to treat high redshift SMBHs with more detailed physical models. In the context of large-scale cosmological simulations, the ASTRID galaxy formation model probes a range of seed masses and implements black hole mergers driven by dynamical friction to realize certain key constraints, such as the $M_\mathrm{BH}-M_\mathrm{stellar}$ relation and the SMBH occupation fraction over cosmic time \citep{Bird_2022, Ni_2022, Zhou_2026}. The SEEDZ suite includes prescriptions for both light and heavy black hole seed formation, and generally identify a difficulty of growing lower-mass seeds \citep{Prole_2026}. The COLIBRE simulations explore multi-mode feedback including jets, finding that super-Eddington accretion is necessary to reproduce the abundance of massive quiescent galaxies at $z \gtrsim 5$ \citep{Schaye_2025, Chaikin_2025, Chaikin_2026}. Given the vast range of scales involved, zoom-in simulations provide a complementary approach by better resolving the small-scale physics of the ISM. This is especially important at high-redshift, where galaxies are more compact, gas-rich, and dynamically turbulent, with bursty star formation histories \citep{Stark_2026}. It is natural to model accretion with sink-based methods \citep{Power_2011}, angular momentum transport via gravitational torques \citep{Angles-Alcazar_2017}, or through subgrid accretion disks \citep{Dubois_2014} in this regime.

Simulations show that secular processes can strongly regulate SMBH growth. Stellar feedback can generate dense clumps with low relative velocities that may be captured by the black hole \citep{Klessen_2000, MacLow_Klessen_2004, McKee_Ostriker_2007}. On the other hand, supernovae feedback in low-mass galaxies can inhibit the infall of dense, cold gas and suppress accretion \citep{Bower_2017, Habouzit_2017, Trebitsch_2018, Hopkins_2022, Byrne_2023, Petersson_2025, Ortame_2026}. Nuclear star clusters may facilitate gas inflow and contribute to accretion  \citep{Partmann_2025, Shin_2025}. And feedback from the very black holes is known to regulate or even hamper their own growth \citep[e.g., more recently,][]{Truong_2021, Husko_2025, Kapahtia_2026} In addition, both simulations and observations indicate that black holes in shallow potential wells may wander away from the centers, further limiting efficient growth \citep{Bellovary_2021, Sharma_2022, Beckmann_2023, Ma_2021}. Taken together, these effects underscore the complex and often competing mechanisms that regulate black hole fueling in realistic, high-$z$ galaxies, motivating a closer examination of the conditions for rapidly growing SMBHs. The ability of ``massive'' black holes to become ``supermassive'' ($M_\mathrm{BH} \geq  10^6 \: \mathrm{M}_\odot$) may not depend solely on gas availability, but also on how they are seeded, positioned, and allowed to accrete. 

In this work, we investigate the challenges of growing SMBHs at high-redshift in simulations. We use the VESTRAL star-by-star cosmological zoom-in simulations of galaxies evolved down to $z \approx 5.5$ in a multiphase interstellar medium, which achieve a baryonic mass resolution of $3\,\rm{M}_\odot$ and sub-parsec spatial resolution at the highest resolution level \citep{Nelson_2027a}. We combine these with analytic parametrizations of black hole seeding, positioning, and accretion in post-processing. Using the simulations as a framework, we identify the conditions under which SMBH growth is suppressed or enhanced. The rest of this paper is organized as follows: Sections~\ref{sec:simulations} and \ref{sec:models} introduce the simulations and our family of black hole accretion models. We first assess the behaviour of Bondi-like models in Section~\ref{sec:bondi}, examining how black hole growth depends on different assumptions for the seeds, their positions, and the surrounding gas. We then turn to other accretion pathways in Section~\ref{sec:beyond_bondi}, before placing these results in the broader context of future black hole modeling in Section~\ref{sec:discussion}. Finally, Section~\ref{sec:conclusions} summarizes our findings on the growth of massive black holes in simulated galaxies in the first billion years.

\begin{figure*}
    \centering
    \hspace{2em}
    \includegraphics[width=0.82\textwidth]{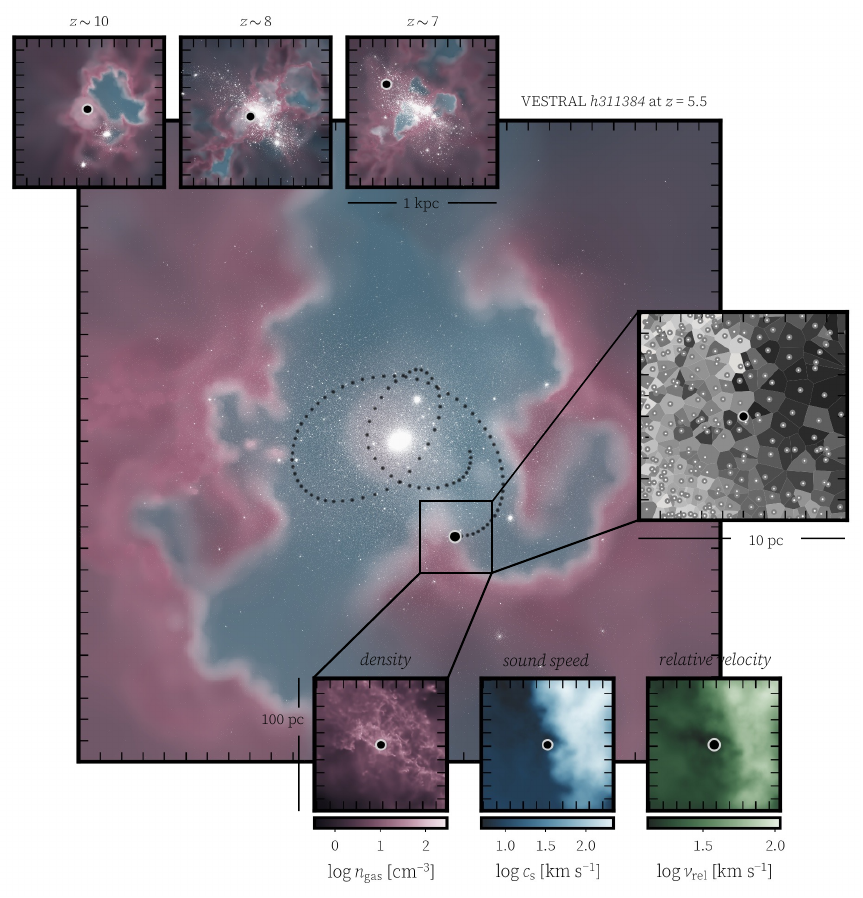} 
    \caption{\textbf{\textit{View of an intermediate mass black hole in a VESTRAL galaxy formation simulation at $z = 5.5$.}} The main image shows a projection of the gas and stars, in a 3 kiloparsec region centred on the host galaxy of the black hole (\textit{black circle}), the only black hole in this simulation. The colormap is bivariate, indicating both the gas mass density (\textit{red shades}) and the effective velocity of the gas $c_\mathrm{s}^2 + v_\mathrm{rel}^2$ (\textit{blue shades}), with $v_\mathrm{rel}$ denoting the relative velocity between the gas and the black hole. At the bottom, we show the corresponding projection of the gas density (\textit{first row}), sound speed (\textit{second row}), and relative velocity (\textit{third row, green shades}) in a 100 parsec region. These gas properties determine the Bondi-Hoyle-Lyttleton accretion rate. We also show the interpolated trajectory of the BH in the past 25 Myr (\textit{dotted path}). At the top, we show a series of time snapshots near the $z \sim 10$ seed time of this BH, before a major galaxy merger at $z \sim 8$, and during a starburst $z \sim 7$ (\textit{left to right}) in a 1 kiloparsec region centred around the black hole. The final image zooms into a 10 parsec region, showing a slice of the Voronoi tessellation of the nearby gas cells.}
    \label{fig:first_view}
\end{figure*}

\section{High-$z$ galaxy simulations with VESTRAL} \label{sec:simulations}

The VESTRAL simulations are high-redshift cosmological zoom-in simulations that achieve subparsec spatial scales and explicitly resolve and model individual stars \citep{Nelson_2027a}. They are designed for the study of galaxy formation within realistic, multiphase environments in the Epoch of Reionization and before. VESTRAL consists of eleven zoom simulations targeting a central halo of $M_\mathrm{halo} = 10^{8 - 10} \: \mathrm{M}_\odot$. The targets are selected from the IllustrisTNG50 simulation \citep{Pillepich_2019,Nelson_2019b} and run to $z = 5.5$ at three target resolution levels: the poorest being \texttt{L14} with $m_\mathrm{bar} = 190 \: \mathrm{M}_\odot$, \texttt{L15} with $m_\mathrm{bar} = 24 \: \mathrm{M}_\odot$, and the best \texttt{L16} with a resolution of $m_\mathrm{bar} = 3 \: \mathrm{M}_\odot$. 

VESTRAL is run with the \textsc{Arepo} moving-mesh code \citep{Springel_2010}, which is capable of solving the coupled evolution of self-gravity and ideal magnetohydrodynamics \citep{Pakmor_2011, Pakmor_2016}, although magnetic fields are not included in VESTRAL. Hydrodynamics are evolved using a second-order finite-volume scheme, while gravity is calculated with a TreePM-based solver. The simulations incorporate numerical improvements to the time integration, gradient estimation, and gravitational force calculation \citep{Pakmor_2016, Springel_2021}, together with an additional gas timestep limiter for stability across the wide range of timescales present at these high resolutions.

\subsection{The sample of VESTRAL black holes}
The friends-of-friends (FoF) algorithm identifies groups of spatially associated dark matter particles, after which \textsc{SUBFIND} is applied to each FoF group to identify and characterize gravitationally bound subhalos \citep{Springel_2001, Dolag_2009}. We define the host galaxy of each black hole to be its parent \textsc{SUBFIND} object, while the corresponding FoF group defines its host halo. The halo mass $M_\mathrm{halo}$ refers to the $M_{\rm 200c}$, the total mass within a radius at which the mean density is 200 times the critical density of the Universe at a given time. For the host galaxy of each black hole, the stellar mass $M_\mathrm{stellar}$ refers to the total mass in stars enclosed within twice the stellar half-mass radius. Since the star-forming gas fluctuates on very short timescales, we calculate the star formation rate (SFR) from the mass of recently formed stars over the 10 Myr preceding each snapshot.

We analyze the black hole population across the VESTRAL suite, with $\sim400$ snapshots each. We select black holes at the final snapshot at $z=5.5$ and, after restricting our sample to galaxies that are uncontaminated by low resolution dark matter particles or gas cells, obtain a sample of $\sim100$ black holes (see Table~\ref{tab:sample} for more details). These hence include black holes seeded in the central galaxy of the target halo of each zoom-in simulation as well as other central or satellite galaxies. In most analysis, we will focus on black holes of galaxies with stellar mass larger than $10^5 \: \mathrm{M}_\odot$ at $z=5.5$: this returns a population of about 40 black holes. For each simulation, we use the highest-resolution realization that has finished and reached $z=5.5$ at the time of writing. More massive haloes are represented by lower-resolution realizations, while less massive haloes are represented by higher-resolution ones. 

\subsection{Star formation and feedback in a multiphase ISM}

The cooling, chemistry, star formation, and stellar feedback physics of VESTRAL comes directly from the Imladris model \citep{Smith_2026}. The physical model, together with the high spatial resolution of the star-forming gas, allows the simulations to explicitly capture the multiphase structure of the interstellar medium (ISM) and of the gas around galaxies, as well as the energy release from individual supernovae \citep{Saha_2026} and the resulting galactic-scale outflows \citep{Smith_2026b}.

Star formation in VESTRAL is modelled with a Jeans mass-based star formation prescription and a star formation efficiency per free-fall time of $\varepsilon_{\mathrm{SF,ff}}=1$ \citep{Smith_2026}. The simulations discretely sample single stars from a Kroupa IMF \citep{Kroupa_2001} over the mass range $0.08 - 150 \: \mathrm{M}_\odot$. All stars above either $3\: \mathrm{M}_\odot$  (\texttt{L16}) or $5 \: \mathrm{M}_\odot$ (\texttt{L15}) are treated individually, depending on the simulation resolution. Lower mass stars are bundled into stellar population particles. In the lower-resolution \texttt{L14} runs, massive stars are also tracked discretely, as members of stellar population particles.

Cooling and chemistry uses the \textsc{Grackle} library \citep{Smith-2_2017} and spans a broad range of temperatures from $T\sim10$ to $10^8$ K, including non-equilibrium primordial chemistry, molecular hydrogen formation, metal-line cooling, the effects of dust through an empirical dust-to-gas ratio, and the impact of the metagalactic background radiation field \citep[see][]{Nelson_2027a}. The star-by-star nature of the simulations enables their evolution and associated mass, energy, radiation, and metal production to be followed explicitly \citep[see][]{Smith_2026}. Stellar feedback therefore comes from \textit{individual} core-collapse, pair-instability, and Type Ia supernovae, HII regions, and stellar winds, together with approximate radiative transfer of the interstellar radiation field, including ionizing, dissociating Lyman-Werner, and photoelectric heating radiation \citep{Smith_2018, Smith_2021}. When the Sedov–Taylor phase is resolved in VESTRAL, each supernova injects $E_{\rm stellar,inj}=10^{51}\,\mathrm{erg}$ of thermal energy into the surrounding gas. For supernovae whose Sedov–Taylor phase is unresolved, feedback is instead injected in the form of momentum.

\subsection{Black hole formation, growth, and feedback}

VESTRAL adopts a relatively simple model for black hole physics, providing a baseline for BH growth and evolution at high-redshift, as well as a reference framework for future, more sophisticated models like we explore in this study. All details are in \citet{Nelson_2027a} and summarized below.

\begin{figure}
    \centering
    \includegraphics[width=0.9\linewidth]{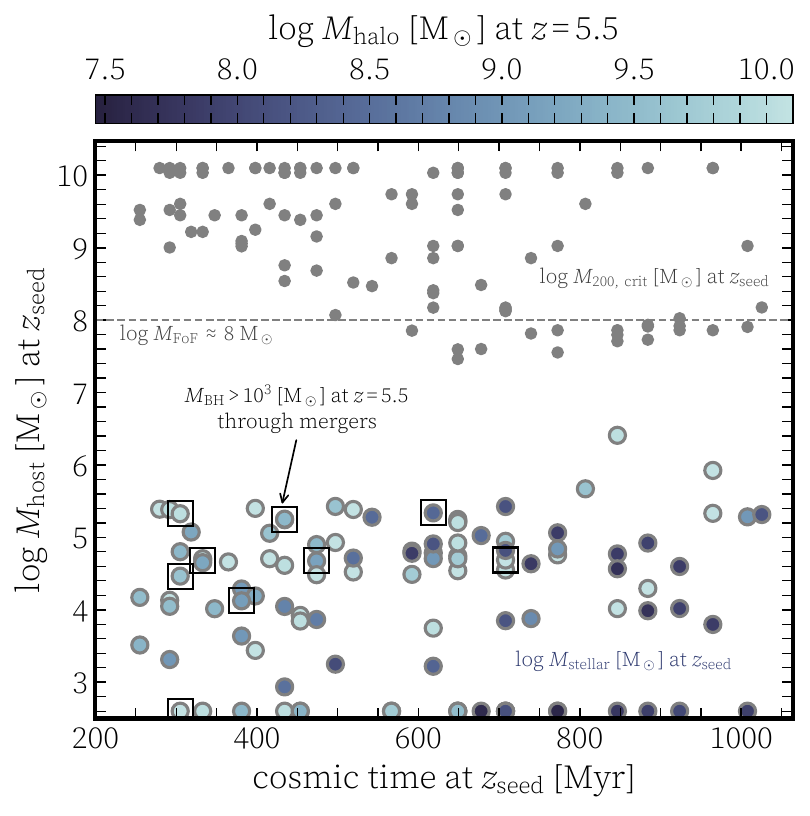}
    \caption{\textbf{\textit{Cosmic time when massive black holes are seeded in VESTRAL galaxies.}} In the fiducial model, $M_\mathrm{BH} \approx 10^{3} \: \mathrm{M}_\odot$ black holes are seeded in halos more massive than $M_\mathrm{FoF} \approx 10^{8} \: \mathrm{M}_\odot$ (\textit{dashed gray line}). We show the stellar mass of host galaxy near the time of seeding, colored by the halo mass at $z = 5.5$. If the host does not have stars at the time of seeding, we place the markers at the bottom of the $y$-axis. For an indication of the seeding criteria, we also mark $M_\mathrm{200, \: crit}$ at the first snapshot where $M_\mathrm{BH} \gtrsim 10^{3} \: \mathrm{M}_\odot$ (\textit{gray dots}). Black holes are seeded anytime between $z = 14 - 6$. We also mark which black holes have grown through mergers (\textit{boxed}); the remaining objects only grow through gas accretion.}
    \label{fig:seed_criteria}
\end{figure}

\begin{table}
    \centering
    \caption{\textbf{\textit{The set of VESTRAL simulations used in this study}}, listing the final halo mass of the target halo and the number of black holes identified in each run. There are eleven simulations spanning target halo masses of $M_\mathrm{halo} = 10^{8} - 10^{10.3} \: \mathrm{M}_\odot$, with a total of 106 black holes. Of these, 41 reside in galaxies more massive than $10^5  \: \mathrm{M}_\odot$ in stars at $z = 5.5$ and their numbers are listed in the last column. More massive haloes are taken at lower resolution (\texttt{L14}), while less massive haloes are taken at higher resolution levels (\texttt{L15} and \texttt{L16}) for a more complete sample at $z = 5.5$.}
    \begin{tabular}{l|c||c|c|c}
        \toprule
        \textbf{Halo Run} &\textbf{Level} & log $M_\mathrm{halo}$ [M$_\odot$] & \textbf{\# BHs} &  this work \\
        \hline
        h1958 & L14 & 10.3 & 55 & 19  \\
        h5072 & L14 & 10.0 & 22 & 3 \\
        h15581 & L14 & 9.6 & 9 & 5 \\
        h23908 & L14 & 9.6 & 6 & 2\\
        h31619 & L15 & 9.1 & 4 & 4\\
        h73172 & L15 & 9.1 & 5 & 4 \\
        h219612 & L16 & 8.7 & 1 & 1 \\
        h311384 & L16 & 8.6 & 1 & 1\\
        h446076 & L16 & 8.2 & 1 & 1\\
        h539722 & L16 & 8.3 & 1 & 1\\
        h844537 & L16 & 8.0 & 1 & 0\\
        \bottomrule
    \end{tabular}
    \label{tab:sample}
\end{table}

\subsubsection{Seeding of intermediate mass black holes}

\begin{figure*}
    \centering
    \hspace{0.5em}
    \includegraphics[width=1.0\textwidth]{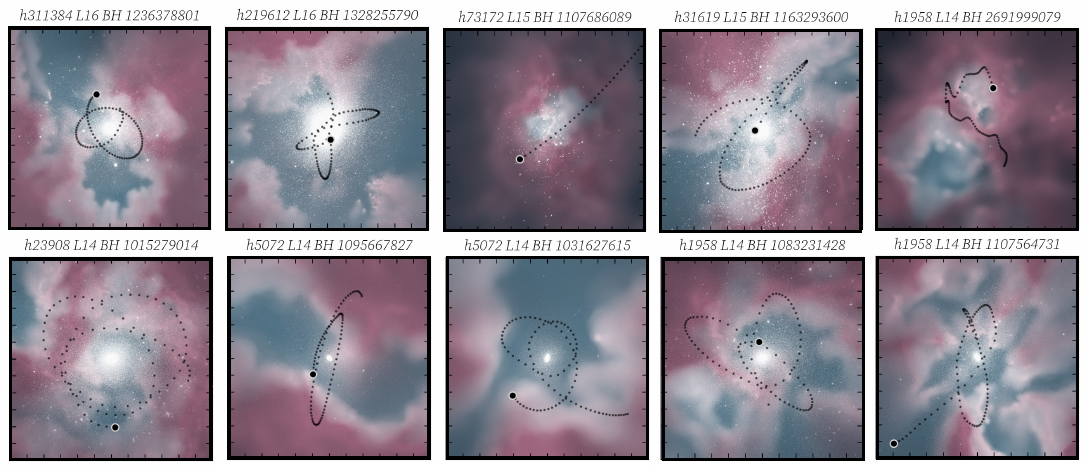}
    \vspace{1em}
    \caption{\textbf{\textit{View of intermediate mass black holes in the VESTRAL simulations at $z = 5.5$.}} Following Figure~\ref{fig:first_view}, each of the images show a projection of the gas and stars, in a 3 kiloparsec region centered on the host galaxy of the black holes (\textit{black circle}). The colormap is bivariate, indicating both the gas mass density (\textit{red shades}) and the effective velocity of the gas $c_\mathrm{s}^2 + v_\mathrm{rel}^2$ (\textit{blue shades}). We show the interpolated trajectory of black in the past 25 Myr (\textit{dotted path}). The black holes move on kiloparsec scales throughout their host galaxies, sometimes orbiting dense nuclear stellar complexes and, in other cases, following irregular trajectories shaped by the highly structured ISM. The dynamics of the black holes is influential to their ability to grow. As they move, the black holes encounter a diversity of gaseous environments spanning a broad range densities, temperatures, and motions.}
    \label{fig:wandering}
\end{figure*}

Massive black holes are seeded once a dark matter halo exceeds a specified mass threshold. Specifically, a $M_{\rm seed}=10^3 \; \mathrm{M}_\odot$ black hole is placed into every halo with $M_{\rm FoF} \geq 10^8 \; \mathrm{M}_\odot$ that does not already contain a black hole, replacing the highest-density gas cell in the halo and also acquiring mass from its neighbouring gas cells. This allows intermediate mass black holes to form as early as $z \sim 15 - 17$ in VESTRAL. The initial BH velocity is the mass-weighted mean of the gas it seeds from.

Figure~\ref{fig:first_view} provides a first look at a black hole in VESTRAL, illustrating its position within the host galaxy and the surrounding gas environment across several spatial scales. The black hole moves through the ISM on kiloparsec scales, with its trajectory over the preceding 25 Myr tracing its recent motion through the galaxy. The gas properties show substantial spatial variation, highlighting the inhomogeneity of the medium around the black hole. Figure~\ref{fig:seed_criteria} shows when the black holes in our sample were first seeded, and the properties of their host galaxies at that time. The black holes present at $z=5.5$ were seeded across a broad range of cosmic time, corresponding to $z \approx 14 - 6$, reflecting the diversity of halo assembly histories. In 85 per cent of cases, black holes are seeded after the first stars have formed in their host galaxies, which can already have stellar masses of up to $M_\mathrm{stellar} \approx 10^6 \: \mathrm{M}_\odot$.

\subsubsection{Accretion using the canonical Bondi method} \label{subsubsec:fiducial}

Black holes are modelled as sink particles that accrete gas continuously from their local surroundings \citep{Springel_2005, Vogelsberger_2013}. The accretion rate follows the Bondi-Hoyle-Lyttleton prescription. This model describes accretion onto a point mass moving through a uniform gaseous medium that is non-self-gravitating, non-radiative, and without angular momentum \citep{Hoyle_Lyttleton_1939, Bondi_Hoyle_1944}:
\begin{equation}
    \qquad \dot{M}_{\rm BH} = \frac{4\pi G^2 M_{\rm BH}^2 \rho} {(c_s^2+v_{\rm rel}^2)^{3/2}} \label{eq:1-BHL}
\end{equation}
where $\rho$, $c_s$, and $v_{\rm rel}$ denote the local gas density, sound speed, and relative velocity, averaged over a sphere of radius $R$ around the SMBH in a kernel-weighted fashion where $R$ is chosen such that the number of enclosed gas cells in the sphere is equal to:
\begin{equation}
    \quad N = 150 \left(\frac{m_\mathrm{gas}}{3 \: \mathrm{M}_\odot}\right)^{-1/5}
    = \sum_i \left(\frac{m_i}{m_\mathrm{bar}}\right) w(r_i, R) \label{eq:hsml}
\end{equation}
where $r_i$ is the distance to the gas cell with mass $m_i$, and $w$ is the cubic spline kernel. To prevent the accretion rate from exceeding the locally available gas supply, we impose a limit such that an SMBH can remove at most $90$ per cent of the mass of each available gas cell in the accretion region in a single timestep, and further restrict the accretion to a radius of $r_{\rm acc,max}=10$ pc. When the SMBH is located in a low-density environment, its neighbour kernel can become considerably larger. Imposing an upper limit therefore ensures that the accretion region remains fixed in size and independent of the local gas cell distribution \citep[see][]{Nelson_2027a}. The gas is continuously drained from cells in the resulting region. We allow the SMBH to accrete up to ten times $\dot{M}_\mathrm{Edd}$,
\begin{equation}
    \qquad \dot{M}_{\rm Edd} = \frac{4\pi G M_{\rm BH} m_p} {\epsilon_r \sigma_Tc} \label{eq:Eddington}
\end{equation}
where $\epsilon_r = 0.1$ is the radiative efficiency, $m_p$ is the proton mass, $\sigma_T$ is the Thomson cross-section, and $c$ is the speed of light.

The three local gas properties entering Equation~\ref{eq:1-BHL} are illustrated in Figure~\ref{fig:first_view} for our example black hole in VESTRAL at $z=5.5$. The spatial variations in gas density and effective velocity, $v_\mathrm{eff}^2 = c_s^2+v_\mathrm{rel}^2$, highlight the inhomogeneity of the medium through which the black hole moves. Zooming in reveals the local gas density, sound speed, and relative velocity that determine the fiducial accretion rate and are evaluated over the black hole's neighbor kernel. At smaller scales, the surrounding gas is resolved into individual Voronoi cells, illustrating the discretized gas distribution from which these local properties are estimated.

\subsubsection{Black hole dynamics}

Black holes are allowed to move freely under the resolved gravitational forces of the simulation, without any artificial repositioning to the potential minimum of their host halos. At the resolution achieved by VESTRAL, this treatment is particularly important: the relatively large black hole-to-gas mass ratio, $M_\mathrm{BH} / m_\mathrm{bar} \sim 300$ and $M_\mathrm{BH} / m_\mathrm{DM} \sim60$ at \textsc{L16} at the time of seeding, makes it possible to follow their motion without relying on subgrid prescriptions commonly introduced to stabilize black hole positions at lower resolution. Instead, black hole trajectories are determined by the resolved gravitational dynamics \citep{Genina_2024}. When two black holes enter one another's neighborhood kernel, they promptly merge, independent of their orbit or relative velocity.

Figure~\ref{fig:wandering} visualizes the motion of black holes with time. In general, they tend to orbit the central galaxy and wander on kiloparsec scales, in some cases orbiting dense nuclear stellar complexes \citep{Pillepich_2026} and in others following irregular trajectories through the structured ISM. These diverse paths illustrate how black holes need not remain at the centers of their host galaxies, instead moving through gas environments with different densities, temperatures, and relative velocities. These orbits have important implications for their subsequent growth, as their accretion rates depend on the local gas properties encountered.

\subsubsection{Purely thermal mode feedback} \label{subsubsec:feedback}

Feedback from accreting SMBHs is modeled using a purely thermal-mode energy injection. The feedback energy 
\begin{equation}
    \qquad \dot{E}_\mathrm{AGN, \: inj} = \epsilon_r \epsilon_f \: \dot{M}_\mathrm{BH} \: c^2
\end{equation}
is injected in the same SMBH kernel-weighted region as used for the accretion region. The simulations adopt a constant $\epsilon_f = 0.05$, and energy injection is continuous in time. This prescription approximates radiative feedback without explicitly following the radiative transfer of UV and X-ray photons, and may therefore not fully capture their actual coupling to the surrounding gas---that is, the feedback energy is injected into the gas cells but does not directly modify their composition.  No mechanical feedback was implemented in the VESTRAL simulations, as the black holes would not reach the relevant mass regime before $z = 5.5$.

\begin{table*}
\caption{\textbf{\textit{Overview of the black-hole seeding, positioning, and accretion models considered in this work.}} The three Bondi-like prescriptions (\textit{left}) modify the standard Bondi-Hoyle-Lyttleton formula by increasing the initial black hole seed mass, pinning black holes to the centres of their host galaxies, or neglecting the relative velocity between the black hole and the surrounding gas (Section~\ref{subsec:bondi-like}), respectively. The three beyond-Bondi prescriptions (\textit{right}) adopt alternative accretion models based on the free-fall rate of the enclosed gas mass (see Section~\ref{subsec:freefall}), gravitational torque-driven inflows from a co-rotating gas disk (Section~\ref{subsec:torque}), and accretion from a small-scale accretion disk (Section~\ref{subsec:disk}) on its dynamical timescale, respectively. The corresponding governing equations and key modifications are indicated below each model, as well as a simple schematic to visualize their differences. $^\star$For these models we also incorporate, as an option, accretion from stellar tidal disruption events (see Section~\ref{subsec:TDE}). The dashed circles represent the BH smoothing length in which the accretion rates are calculating post-processing across all models.}
\centering
\begin{tabular}{ccc|ccc}
\toprule
\multicolumn{3}{c|}{\textit{Bondi-Like}} & \multicolumn{3}{c}{\textit{Beyond Bondi}}                                           \\
\hline
\multicolumn{1}{c}{\textbf{Seeding}} & \multicolumn{1}{c}{\textbf{Positioning}} & \multicolumn{1}{c|}{\textbf{Relative Velocity}} & \textbf{Simple Freefall$^\star$} & \textbf{Gravitational Torques$^\star$} & \textbf{Accretion Disk$^\star$} \\ 
\hline \\
\includegraphics[width=0.135\linewidth]{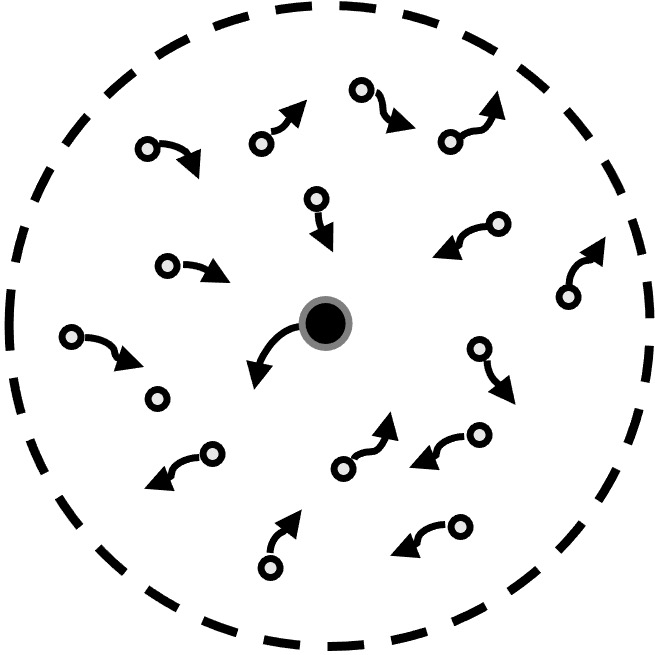}  & \includegraphics[width=0.135\linewidth]{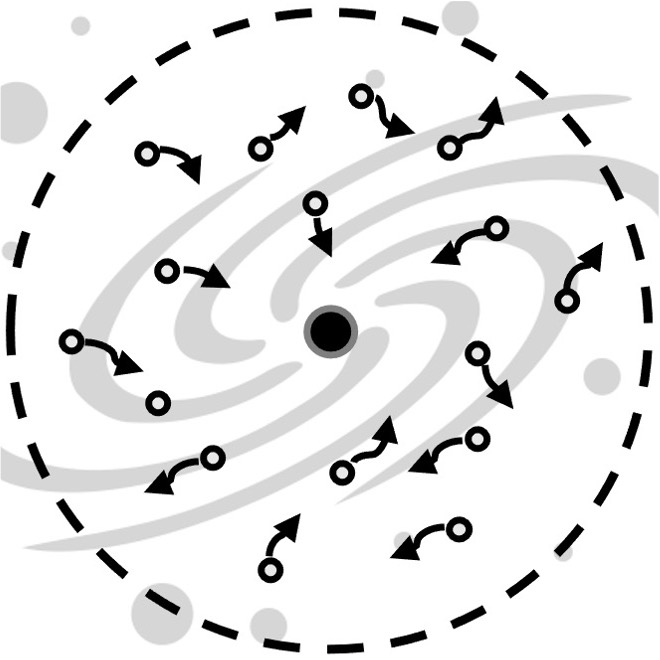} & \includegraphics[width=0.135\linewidth]{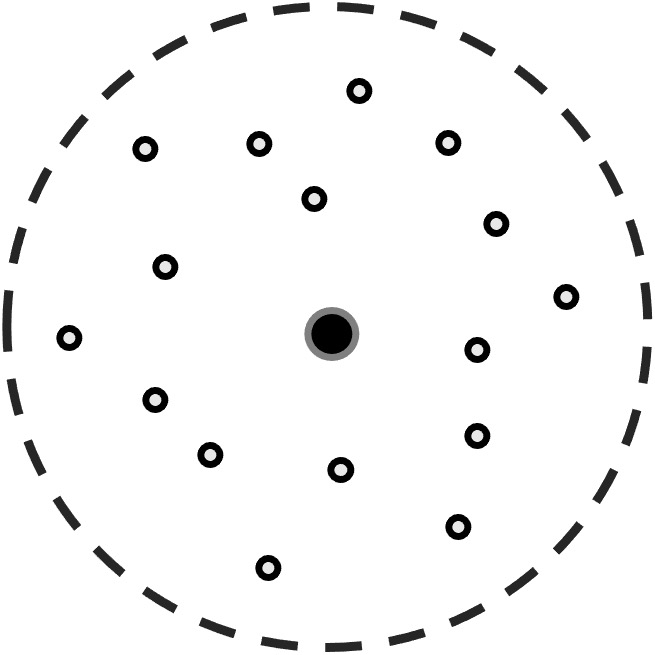} &                     \includegraphics[width=0.135\linewidth]{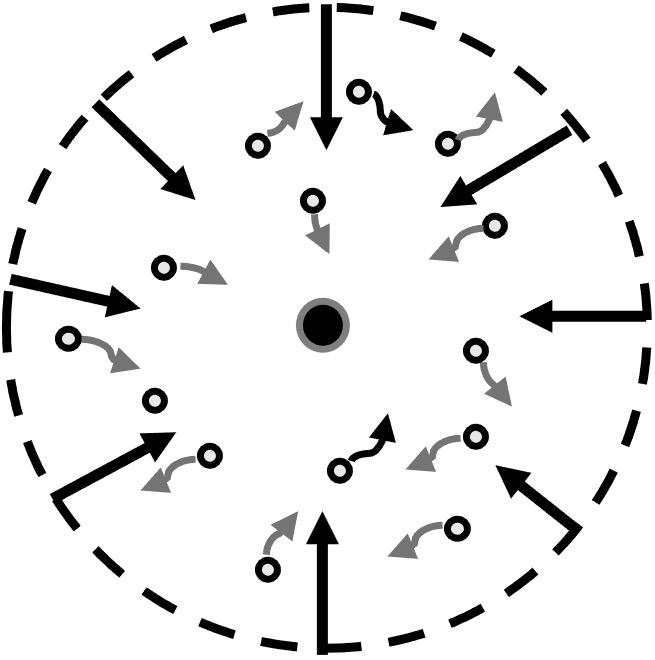}     &  \includegraphics[width=0.135\linewidth]{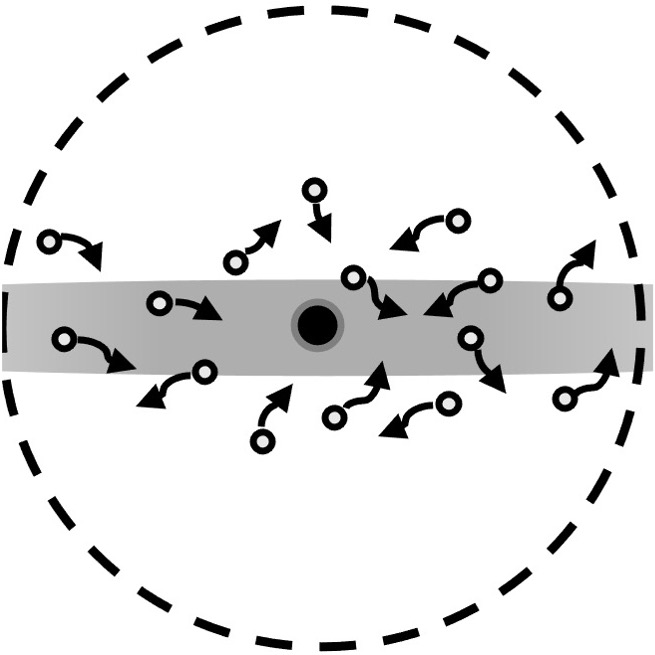} & \includegraphics[width=0.135\linewidth]{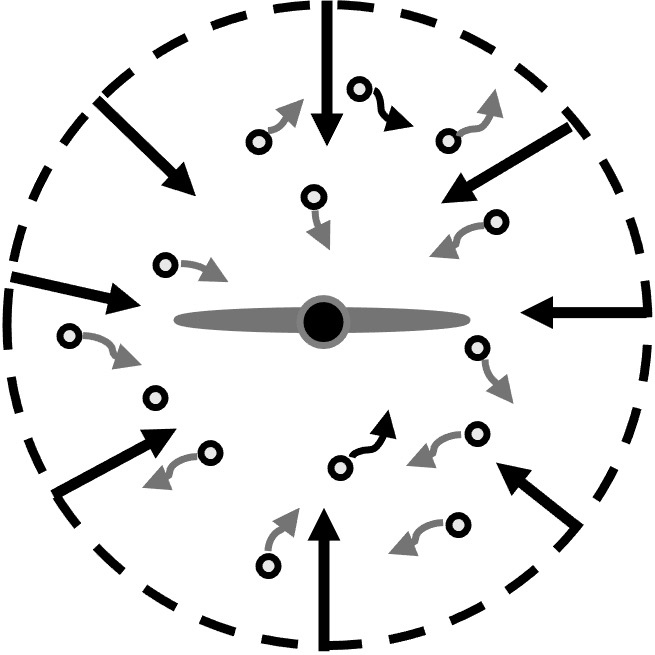}  \\ \\
 Equation~\ref{eq:1-BHL}  &  Equation~\ref{eq:1-BHL}  &  Equation~\ref{eq:2-Bondi}   & Equation~\ref{eq:2-ff}   & Equation~\ref{eq:GTD} & Equation~\ref{eq:disk}   \\
 increase $M_\mathrm{seed}$  &  pin BH to galaxy center  &  remove $v_\mathrm{rel}$   & $M_\mathrm{enc}$ and $t_\mathrm{ff}$   & co-rotating $f_\mathrm{disk}$ &  $m_\mathrm{disk}$ and $t_\mathrm{dyn}$   \\ \\
 \bottomrule \\
\end{tabular}
\label{tab:info}
\end{table*}

\section{Black hole growth in post-processing} \label{sec:models}

In addition to studying the actual evolution of massive black holes in VESTRAL, we can also use the simulations to identify alternative models in post-processing. This approach allows us to systematically vary the assumptions underlying seeding, positioning, and accretion, and to identify the physical conditions that could enable black hole growth. To do so, we calculate the evolution of the black hole mass by integrating its accretion rate measured in post-processing at each snapshot:
\begin{equation}
\qquad M_{\rm BH}(t_{i+1}) = M_{\rm BH}(t_i) + \dot{M}_{\rm BH}(t_i)\,\Delta t_i,
\end{equation}
where $\dot{M}_{\rm BH}(t_i)$ is the BH accretion rate at snapshot $i$ according to a particular model, and $\Delta t_i = t_{i+1}-t_i$ is the time interval between the two snapshots. Thus, the accretion rate is held constant between snapshots, as in a first-order forward Euler integration. 

Three key limitations of the post-processing approach are notable. First, we do not remove gas cells that would have been accreted by the black hole. This approximation is reasonable given the highly bursty nature of these galaxies, in which gas is continually driven into and out of the central regions by the interplay between inflows and feedback. As a result, the gas within the accretion region is continuously replenished and redistributed, and we do not expect the same gas cells to remain within the accretion region over successive time-steps. Second, we do not include black hole mergers in post-processing, as our focus is on exploring growth through accretion. In this respect, the growth in each model could be interpreted as a lower limit. Third, we do not account for the feedback that would have resulted from the post-processed BH growth. If the same model had been implemented on-the-fly, this feedback energy would have impacted the local gas to some degree, almost certainly in the direction of reducing future accretion (see Section~\ref{sec:limitations} for more discussion of feedback). In this sense, the growth for a given model is best interpreted as an upper limit, particularly for the models beyond Bondi, whose implied AGN feedback can exceed that of stellar feedback.

For all our post-processed models, we consider the kernel-weighted gas properties within the smoothing length of the SMBH (Equation~\ref{eq:hsml}). This can differ from the fiducial VESTRAL at times, which limits the accretion region to a maximum radius of 10 physical parsecs. In fact, across all the black holes and snapshots in the our sample, the black holes mostly have smoothing lengths $R$ of Equation~\ref{eq:hsml} greater than 10 pc. This provides consistency across all models, and enables controlled comparisons of their underlying physical prescriptions. We also impose an upper limit on the accretion rate of 10 times the Eddington rate. This is a commonly adopted and physically reasonable value \citep{Volonteri_2015} that also limits the accreted mass relative to the available gas supply, which is not depleted in post-processing. The models in this work are summarized in Table~\ref{tab:info}.

\subsection{Variations of the Bondi-like prescriptions} \label{subsec:bondi-like}

We explore different choices associated with the fiducial Bondi accretion prescription of Section~\ref{subsubsec:fiducial}, including the seeding prescription, which determines the initial black hole mass $M_\mathrm{BH}$, the black hole positioning, and the properties entering Bondi growth.

\subsubsection{Seeding} \label{subsec:seeding}

First, we change the seed mass of a newly formed black hole, testing $M_{\rm seed}=10^4 \; \mathrm{M}_\odot$ rather than the VESTRAL fiducial value of $M_\mathrm{seed} = 1000 \; \mathrm{M}_\odot$. This is particularly important for Bondi-Hoyle-Lyttleton accretion, for which the accretion rate scales quadratically with black hole mass, $\dot{M}_{\rm BHL}\propto M_{\rm BH}^2$ (Equation~\ref{eq:1-BHL}). A low initial seed mass can therefore suppress early accretion and make it difficult for the black hole to enter a regime of rapid growth.\footnote{Previous cosmological simulation suites have sometimes addressed the suppressed growth of low-mass seeds by introducing a `boost' factor, $\alpha$, to the Bondi accretion rate, to account for unresolved high density gas across hot and cold phases \citep{Di_Matteo_2005, Booth_Schaye_2009, Vogelsberger_2013, Dubois_2012, Hirschmann_2014}.} For this variation, we keep the black hole position and the Bondi-Hoyle-Lyttleton model unchanged.

\subsubsection{Positioning} \label{subsec:positioning}

Second, we change the black hole dynamics by repositioning each black hole to the gravitational potential minimum of its host galaxy at every snapshot, as determined via \textsc{SUBFIND}. This isolates the impact of the resolved motion in VESTRAL. For this variation, we keep the seed mass and Bondi-Hoyle-Lyttleton model unchanged, and redefine the smoothing length around the SMBH following Equation~\ref{eq:hsml}. We calculate $v_\mathrm{rel}$ as the kernel-weighted velocity of the gas relative to the subhalo center.

\subsubsection{Gas relative velocity} \label{subsubsec:Bondi}
Third and last, we assess the impact of relative motion between the black hole and surrounding gas, since $\dot{M}_\mathrm{BHL} \propto (c_s^2 + v_\mathrm{rel}^2)^{-3/2}$. In addition to the wandering of the black hole, the surrounding can exhibit substantial local velocity structure. To isolate this effect, we use the form of the Bondi prescription that neglects the relative velocity term \citep{Bondi_1952}, keeping the seed mass and dynamic positions unchanged from the fiducial VESTRAL runs:
\begin{equation}
    \qquad \dot{M}_\mathrm{BH} = \frac{4\pi G^2 M_{\rm BH}^2 \rho} {c_s^3} \label{eq:2-Bondi}
\end{equation}

\subsection{Accretion models ``beyond'' Bondi} \label{subsec:accretion}

The assumptions underlying Bondi accretion are poorly suited to the highly dynamic environments of high-redshift galaxies. This motivates exploring accretion models that extend \textit{beyond} the standard Bondi prescription. We compare three models for the transport of gas to the black hole: freefall, gravitational torques, and accretion through a disk: see Table~\ref{tab:info} and below. 

It is important to note that each accretion prescription introduces its own set of free parameters and modelling choices. The resulting BH growth can therefore depend sensitively on the adopted parameter values, particularly for prescriptions that allow rapid or super-Eddington accretion. Our comparisons should therefore be interpreted as tests of the underlying models together with their particular assumptions. We choose parameter ranges based on commonly adopted values in the literature. In all cases, we retain the dynamic black hole positions from the simulations themselves, and measure all gas properties with the same, kernel-weighted method within the SMBH neighbourhood radius $R$ from Equation.~\ref{eq:hsml}, unless otherwise noted.

\subsubsection{Simple freefall} \label{subsec:freefall}

In the freefall model, the accretion rate $\dot{M}_\mathrm{freefall}$ is simply set by the amount of available gas and the free-fall timescale $t_\mathrm{ff}$ around the black hole, and is given by:
\begin{equation}
    \qquad \dot{M}_\mathrm{BH} = \varepsilon_\mathrm{ff} \frac{M_\mathrm{gas}}{t_\mathrm{ff}} 
    \quad \text{where} \quad 
    t_\mathrm{ff} = \sqrt{\frac{\pi^2 R^3}{8 G M_\mathrm{tot}}}
    \label{eq:2-ff}
\end{equation}
The total mass $M_\mathrm{tot}$, enclosed within the usual aperture, includes gas, stars, and dark matter as well as the black hole. $\varepsilon_{\mathrm{ff}}$ is the efficiency with which gas within the aperture is accreted over a free-fall timescale. We adopt a nominal value of $\varepsilon_{\mathrm{ff}} = 0.01$, and explore between $\varepsilon_{\mathrm{ff}} = 0.005$ and $\varepsilon_{\mathrm{ff}} = 0.05$ as reasonable lower and upper limits. The physical upper limit of this efficiency is unclear, and can represent competition from stellar feedback or accretion disks winds, as well as non-axisymmetric gravitational torques and residual angular momentum \citep{Angles-Alcazar_2017,Hopkins_2010}. A key advantage of this model is its interpretability: $\varepsilon_{\mathrm{ff}}$ directly specifies the fraction of gas within the aperture that is accreted by the black hole per free-fall time. In general, freefall-based accretion models are efficient and can lead to rapid BH growth. However, the resulting growth is directly dependent on the uncertain efficiency parameter.

\begin{figure*}
    \centering
    \includegraphics[width=0.75\linewidth]{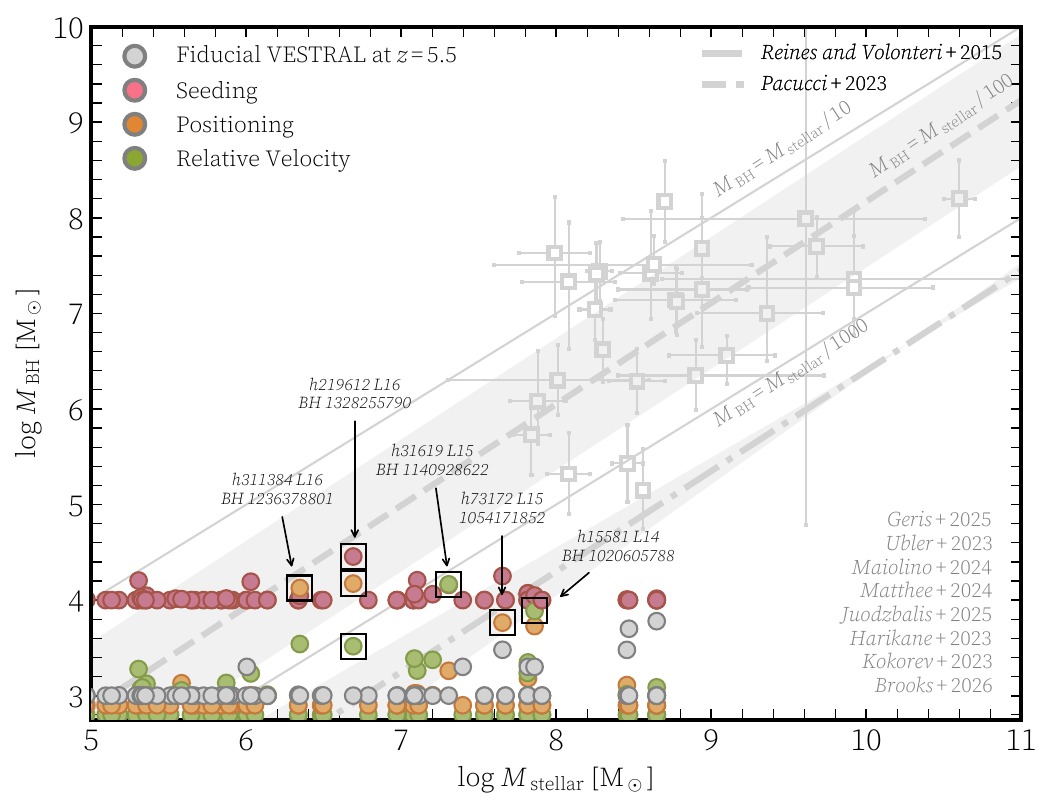}
    \caption{\textbf{\textit{The $M_\mathrm{BH}-M_\mathrm{stellar}$ relation at $z \approx 5.5$, contrasting four implementations of Bondi-like accretion models.}} We compare the fiducial VESTRAL results \textit{(gray)} with black hole masses obtained by, in post-processing, increasing the initial seed mass to $M_\mathrm{seed} = 10^{4} \; \mathrm{M}_\odot$ \textit{(red)}, pinning the black hole to the gravitational potential minimum of its host galaxy \textit{(orange)}, and neglecting the relative velocity of the surrounding gas \textit{(green)}. Each black hole is represented by four markers, all placed at the stellar mass of its host galaxy; black holes that remain at the seeding mass of $10^3 \; \mathrm{M}_\odot$ are artificially offset among models at the bottom of the plot to enhance readability. Overall, when adopting Bondi-like accretion prescriptions, the growth of massive black holes in VESTRAL remains limited regardless of our choices for seed mass and positioning. We label selected cases of black holes that grow significantly more in post-processing than in the fiducial runs (\textit{boxed}; further explored in Section~\ref{sec:bondi}). For reference, we also show observational data in the background.}
    \label{fig:bondi-like}
\end{figure*}

\subsubsection{Gravitational torque-driven accretion} \label{subsec:torque}

We account for the angular momentum of the material surrounding a black hole by using the gravitational torque-driven accretion model introduced by \citet{Hopkins_2011}. This is an accretion prescription explored in post-processing \citep{Angles-Alcazar_2013} and on-the-fly \citep{Angles-Alcazar_2017,Wellons_2023, Byrne_2024} in the FIRE cosmological zoom-in simulations. In particular, \citet{Marszewski_2026} shows that the torque-driven model can produce substantial BH growth towards the observed abundance of AGN at $z\sim5$--$7$ galaxies. In this model, the accretion rate is given by:
\begin{align}
    \qquad \dot{M}_\mathrm{torque} = 
    \varepsilon_\tau \: f_\mathrm{disk}^{5/2} \; 
    \left(\frac{M_\mathrm{BH}}{10^{8} \; \mathrm{M}_\odot}\right)^{1/6}
    \left(\frac{M_\mathrm{tot}}{10^{9} \; \mathrm{M}_\odot}\right) \notag \\
    \qquad\qquad\qquad
    \left(\frac{R}{100 \; \mathrm{pc}}\right)^{-3/2}
    \left(1 + \frac{f_0}{f_\mathrm{gas}}\right)^{-1}
    \frac{\mathrm{M}_\odot}{\mathrm{yr}}
    \label{eq:GTD}
\end{align}
Here, $\varepsilon_{\tau} = 5$ is the free parameter that sets the normalization of the black hole--galaxy scaling relation. We explore the range $\varepsilon_{\tau} = 1$ and $\varepsilon_{\tau} = 10$ as reasonable lower and upper limits. The disk fraction, $f_{\mathrm{disk}} = M_{\mathrm{disk}}/M_{\mathrm{tot}}$, characterizes the fraction of the baryonic mass that is rotationally supported. We estimate $M_{\mathrm{disk}}$ from the baryonic material that rotates in the same direction as the net angular momentum of the baryons, while the remaining counter-rotating material is used to estimate the non-rotating mass. The total baryonic mass, $M_{\mathrm{tot}}$, is the combined mass of gas and stars, and $f_{\mathrm{gas}}$ denotes the corresponding gas fraction. The parameter $f_0 = 0.3 \: f_\mathrm{disk}^2 (M_\mathrm{disk} / 10^{9} \; \mathrm{M}_\odot)^{-1/9} $ sets the gas fraction at which the accretion rate begins to be suppressed by stability of the disk.

In our implementation, we make these measurements within the fiducial aperture \(R\), defined in Equation~\ref{eq:hsml}. Note that the torque-driven model is designed with larger, galactic-scale measurements in mind. Our aperture is therefore somewhat smaller and more focused on the nuclear regions, although it must be considered in relation to the (much smaller) sizes of our high-redshift galaxies. As implemented, this model connects gravitational torques in the center of the galaxy to the unresolved accretion flow around the black hole. In VESTRAL, the black hole neighbourhood radii vary with time and from galaxy to galaxy, ranging from a few parsecs to a few hundred parsecs. Previous implementations have adopted different aperture definitions, e.g. \citet{Marszewski_2026} use a fixed aperture of $R = 100$ pc. 

\vspace{-0.6em}

\subsubsection{Accretion disk} \label{subsec:disk}

We next consider a model that accounts for the formation of a small-scale accretion disk around the black hole. We adopt an $\alpha$-disk-inspired prescription of \citet{Shakura_1973}, following the implementation of \citet{Weinberger_2025}. Unlike more detailed disc models, our implementation does not explicitly model the internal structure or angular-momentum transport of an accretion disc \citep[e.g.][]{Fiacconi_2018,Shin_2025}. Instead, it provides a prescription in which gas is added to an effective disk reservoir and is accreted by the BH on a finite timescale.

As in the simple freefall model, we first estimate the gas supply from the radial inflow of gas within the kernel-weighted aperture, with each gas element of mass $m_i$ contributing according to its free-fall timescale, following Equation~\ref{eq:2-ff}. The inflowing gas mass $\Delta m_\mathrm{in}$ is then added to a subgrid and evolving accretion-disk mass $m_\mathrm{BH, \: disk}$ at each timestep, and the BH accretion rate is determined by the mass available divided by the dynamical timescale $t_\mathrm{dyn}$:
\begin{equation}
    \dot{M}_\mathrm{BH} = \varepsilon_\mathrm{acc} \frac{m_\mathrm{BH, \: disk} + \Delta m_\mathrm{in}}{t_\mathrm{dyn}}
    \; ; \;
    t_\mathrm{dyn} = 42 \; \mathrm{Myr} \; \left(1 + \frac{M_\mathrm{BH}}{m_\mathrm{BH, \: disk}} \right)^{0.4}
    \label{eq:disk}
\end{equation}
This timescale depends on the BH-to-disk mass ratio and therefore allows the rate at which the black hole is fed to respond to the evolving properties of the disk. We explore a range of outcomes by varying the accretion efficiency $\varepsilon_\mathrm{acc} = 0.5$, between lower and upper limits of $\varepsilon_\mathrm{acc} = 0.1$ and $\varepsilon_\mathrm{acc} = 1.0$, respectively.

\subsubsection{Stellar Tidal Disruption Events} \label{subsec:TDE}

VESTRAL allows us to investigate BH growth related to stellar disruption, as massive stars are realized with individual particles. This provides direct information on the stellar environments surrounding black holes. In particular, in addition to accretion from the surrounding gas, black holes can grow through the tidal disruption and subsequent accretion of stars that pass sufficiently close to them \citep{Stone_2017, Lee_2023, Kritos_2026}.

Following \citet{Pfister_2021}, we estimate the tidal disruption event (TDE) rate by considering the stellar loss cone, defined as the region of orbital phase space corresponding to stellar trajectories with sufficiently small pericentre distances to encounter the black hole. The loss cone is divided into an empty and a full regime according to the relative timescales for stellar diffusion and radial orbital motion. Within the critical radius, $r < r_\mathrm{c}$, the diffusion timescale $T_\mathrm{r}$ is longer than the radial period, such that the loss cone is depleted faster than it is replenished. This defines the TDE rate for an empty loss cone:
\begin{equation}
\qquad \Gamma_\mathrm{empty} = \frac{M(r_\mathrm{c})} {m_\star T_\mathrm{r}(r_\mathrm{c})}.
\end{equation}
At larger radii, $r > r_\mathrm{c}$, diffusion occurs on a timescale shorter than the radial period, resulting in a full loss cone with a TDE rate:
\begin{equation}
\qquad \Gamma_\mathrm{full} = 2\pi G q^{4/3} r_\star \frac{\rho(r_\mathrm{c})}{\sigma(r_\mathrm{c})},
\end{equation}
where $q=M_\mathrm{BH}/m_\star$, with $m_\star$ denoting the mass of the star and $r_\star$ representing the stellar radius, estimated using main-sequence relations. The quantities $M, \rho$, and $\sigma$ are the stellar mass, density, and the velocity dispersion all evaluated at the critical radius, from Equation 18 of \citet{Pfister_2021}. The total TDE rate is given by the sum of the contributions from the two regimes, $\Gamma_\mathrm{TDE} = \Gamma_\mathrm{empty}+\Gamma_\mathrm{full}$, which we translate into an accretion rate:
\begin{equation}
\qquad \dot{M}_\mathrm{BH} = \varepsilon_\mathrm{td} \: \Gamma_\mathrm{TDE} \: m_\star
\label{eq:TDE}
\end{equation}
where $\varepsilon_\mathrm{td}=0.5$ is the fraction of disrupted stellar material assumed to fall back onto the black hole. We explore a range of outcomes by varying $\varepsilon_\mathrm{td}$ between $0.1$ and $1.0$, as lower and upper limits, respectively. After calculating the accretion rate from TDEs, we include this contribution alongside the gas accretion rates from the freefall, gravitational torque, or accretion disk model.

\section{Results: SMBH Growth with Bondi Accretion} \label{sec:bondi}

\begin{figure*}
    \centering
    \includegraphics[width=0.88 \linewidth]{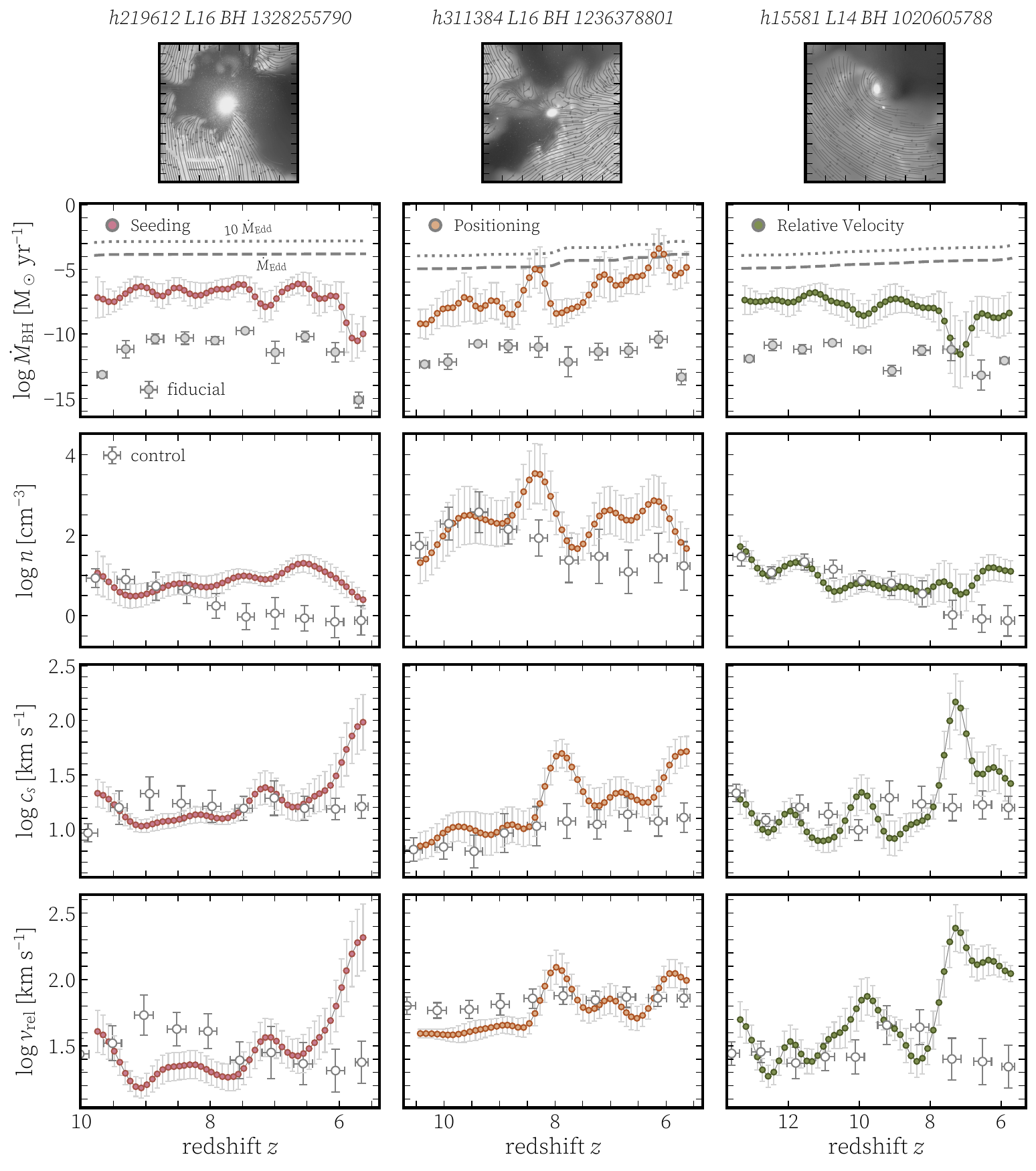}
    \caption{\textbf{\textit{Evolution of three example VESTRAL black holes that exhibit appreciable growth in one of three Bondi-like model variations of Figure~\ref{fig:bondi-like}}}. The gas and stellar map is pictured at the top. The first column illustrates a special case in which the black hole is seeded with a higher mass (\textit{red}). The second column shows a case in which black holes are repositioned to the centres of their host galaxies (\textit{orange}). The third column illustrates a case in which the gas relative velocity is omitted from the Bondi–Hoyle–Lyttleton accretion prescription (\textit{green}). The subsequent panels show the evolution of the accretion rate in post-processing (\textit{orange circles}) compared to the fiducial simulation (\textit{gray circles}), followed by the gas density, sound speed, and relative velocity compared to the average across other VESTRAL black holes which do not grow significantly when pinned to the galaxy center (\textit{open circles}). In these special cases of growth, black holes in galaxies with high, central stellar concentrations are exposed to environments with higher densities and lower relative velocities, which may contribute to the enhanced accretion rates. The plotted evolution shows the moving average over windows of $\sim$5 Myr, with errorbars indicating the standard deviation in each. The $\dot{M}_\mathrm{Edd}$ (\textit{gray dashed}) and $10 \: \dot{M}_\mathrm{Edd}$ (\textit{gray dotted}) limits are also shown for reference.}
    \label{fig:Bondi-like_cases}
\end{figure*}

\begin{figure*}
    \centering
    \includegraphics[width=0.9 \linewidth]{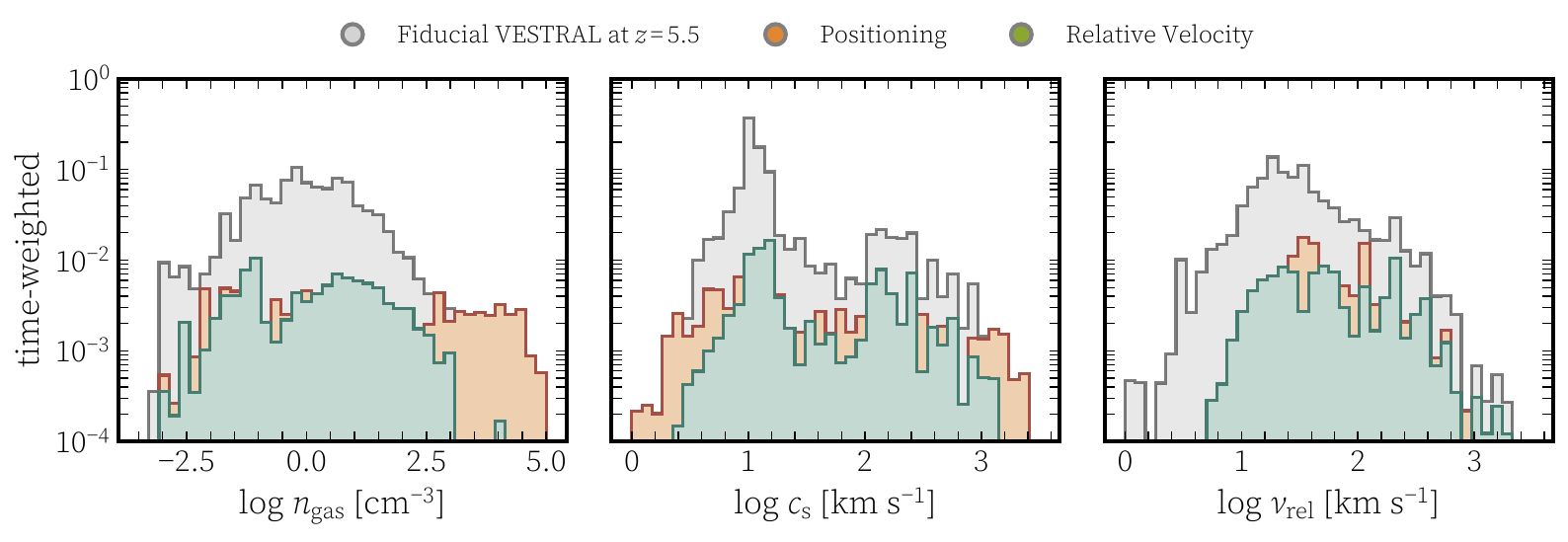}
    \caption{\textbf{\textit{Distributions of gas properties surrounding black holes in VESTRAL.}} From left to right, the panels show the time-weighted distributions of the gas number density, sound speed, and relative velocity within 10 pc of the black holes, accumulated across all snapshots. We compare the VESTRAL sample (\textit{gray}) with the cases in which black holes grow significantly when they are pinned to the galaxy center (\textit{orange}) or when $v_\mathrm{rel}$ is neglected in the accretion prescription (\textit{green}); see also Figure~\ref{fig:Bondi-like_cases}. Black holes pinned to the galaxy center spend more time in denser gas, whereas neglecting $v_\mathrm{rel}$ allows black holes to accrete in environments characterized by higher relative velocities. The three sample occupy a similar range of sound speeds. These differences highlight the distinct roles of the local gas properties and the black hole's relative motion in shaping the accretion environment.}
    \label{fig:bondi-hists}
\end{figure*}

Figure~\ref{fig:bondi-like} presents the $M_\mathrm{BH}-M_\mathrm{stellar}$ relation in the VESTRAL simulations \textit{(gray circles)} at $z = 5.5$ along with the black hole masses obtained through post-processing with other Bondi-like variations \textit{(coloured circles)}. For comparison, we also show observational inferences from $z \gtrsim 5$ across JWST surveys (JADES -- \citealt{Geris_2026}; GA-NIFS -- \citealt{Ubler_2023}; \citealt{Maiolino_2024, Matthee_2024, Juodzbalis_2024, Harikane_2023, Kokorev_2023}; also CEERS, RUBIES, GLASS -- \citealt{Brooks_2026}) as well as scaling relations from high-redshift \citep{Pacucci_2023} and the local Universe \citep{Reines_Volonteri_2015}. We include lines for reference at $M_\mathrm{stellar} / M_\mathrm{BH} = 10, 100$ and $1000$. This shows that our fiducial gas accretion model prevents significant BH growth in the first billion years.

To understand the limited black hole growth, we recall that the Bondi-Hoyle-Lyttleton formula depends on the following key quantities: the black hole mass $M_\mathrm{BH}$, as well as the gas density $\rho$, sound speed $c_s$, and relative velocity $v_\mathrm{rel}$. We explore the role of each in setting the growth via Bondi. In particular, Figure~\ref{fig:bondi-like} shows the results of changing the seed mass \textit{(red)}, positioning scheme \textit{(orange)}, and dependence on the gas motions \textit{(green)}. 

Overall, across the black hole population, the growth of massive black holes in VESTRAL remains limited, regardless of whether the seed mass is $10^4$ instead of $10^3\,M_\odot$ (\textit{red circles} in Figure~\ref{fig:bondi-like}; see also Section~\ref{subsec:seeding}), and even when black holes are pinned to the potential minimum of their host galaxies (\textit{orange circles} and Section~\ref{subsec:positioning}). A handful of black holes do grow in these two alternative implementations, but the effect is confined to a tiny fraction of the population. On the other hand, neglecting the relative velocities between black holes and the surrounding gas (\textit{green circles} and Section~\ref{subsubsec:Bondi}) appears to allow some growth in more than just a handful of individual cases. Still, with Bondi-like accretion models, black holes seeded at $10^{3-4}\,M_\odot$ in galaxies with stellar masses $\lesssim 10^6\,M_\odot$ at the seeding time do not appear to grow beyond $10^{4.5}\,\ M_\odot$ within the first billion years of cosmic evolution. The six VESTRAL black holes that grow beyond their seed mass level do so thanks to mergers (see gray markers in Figure~\ref{fig:bondi-like}, in galaxies more massive than about $10^7\,M_\odot$, and Figure~\ref{fig:seed_criteria}). As we do not implement black hole mergers in the post-processing scenarios, the results of Figure~\ref{fig:bondi-like} shall be intended as lower limits.

The corresponding accretion rates for selected cases are shown in Figure~\ref{fig:Bondi-like_cases}, which we discuss further below. In particular, there we show example black holes that have some of the most significant growth in each of these three cases. Each column represents a different black hole. The top panel shows the projected gas density within a 3 kpc region around the black hole, with stars as point-like particles, at \textit{z} $=5.5$. The second row shows the black hole accretion rates, obtained in post-processing as a function of redshift. The third, fourth, and fifth rows quantify the density, the sound speed and relative velocity of the surrounding gas, respectively (Equation~\ref{eq:hsml}). All curves are shown at moving averages over windows of $\sim5$ Myr. In the second and third row, each black hole evolution in post-processing is contrasted to that in the fiducial VESTRAL model and simulation (\textit{gray markers}). In the three bottom panels, open circles indicate the sample-averaged values of the other black holes, measured in post-processing.

\subsection{Heavy seeds occasionally accelerate growth}
\label{results:seeding}

When we increase the seed mass from $M_\mathrm{seed} = 10^3$ to $10^4 \: \mathrm{M}_\mathrm{\odot}$, one of the black holes is able to grow appreciably, to $M_\mathrm{BH} \sim 10^{4.5} \: \mathrm{M}_\odot$. From the left column of Figure~\ref{fig:Bondi-like_cases}, its accretion rates are generally higher than those in the fiducial simulation. This is consistent with the black hole residing in denser gas, with $n \sim  10 \: \mathrm{cm}^{-3}$, compared to the control-sample late-time average of $n \sim 1 \: \mathrm{cm}^{-3}$. This provides favourable conditions that increase $\dot{M}_\mathrm{BH}$, further boosted by its quadratic dependence on black hole mass. This enhancement is, however, not universal. Black hole accretion in a turbulent environment is expected to be stochastic, which can wash out the effects of the initial seed mass over time \citep{Shi_2024}. Consequently, only a tiny fraction of sufficiently massive seeds may undergo significant growth, for example by encountering a dense gas clump that provides one or more episodes of high accretion. 

\subsection{BHs wander rather than sink to the galaxy center}
\label{results:positioning}

The impact of the relative motion of a black hole through its background gaseous environments is tested, to first order, via the pinning implementation of Section~\ref{subsec:positioning}. In this case, a few black holes are able to grow to $M_\mathrm{BH} \sim 10^{4} \: \mathrm{M}_\odot$ by \textit{z} $=5.5$, although the majority remain close to their initial seed mass, with the total black hole growth remaining comparable to that in the fiducial VESTRAL implementation.  Even among the growing black holes, accretion rates generally remain below the Eddington limit, although they can exceed it during selected periods. During these same periods, the ambient gas densities also exceed those in both the fiducial implementation and of the control sample, as illustrated by the middle column of Figure~\ref{fig:Bondi-like_cases}. 

Crucially, all black holes that grow in this implementation reside in galaxies with high central stellar concentrations, four of which already host nuclear star clusters by $z = 5.5$ \citep{Pillepich_2026}. This is consistent with the picture summarized by \citet{Neuymayer_2020}, who has proposed nuclear star clusters as potential sites and mechanisms for rapid black hole growth at high redshift. Nuclear star clusters may also help sustain gas inflows toward the galaxy centre even in the presence of stellar feedback, potentially enhancing black hole accretion  \citep{Partmann_2025, Partmann_2026}. However, as our test demonstrates, this requires the black hole to remain sufficiently close to the nuclear region to benefit from the enhanced gas supply, and not all nuclear star clusters seem to be associated to black holes that grow effectively even when they are pinned to the potential minimum. 

Finally, pinning black holes to the galaxy center may facilitate their growth by reducing their relative velocities with respect to the surrounding ISM. This is further compounded by the fact that low-mass galaxies have less well-defined gravitational potential minima toward which the black holes can sink \citep{Di_Matteo_2013}. The result is that black holes can orbit at significant distances from their host centres, and for significant time. This is particularly true if the seeding location is off-centre. Even if the black hole is seeded at the center, processes such as mergers may displace the black hole by rapidly modifying the local potential. 

\begin{figure*}
    \centering
    \includegraphics[width=0.75\linewidth]{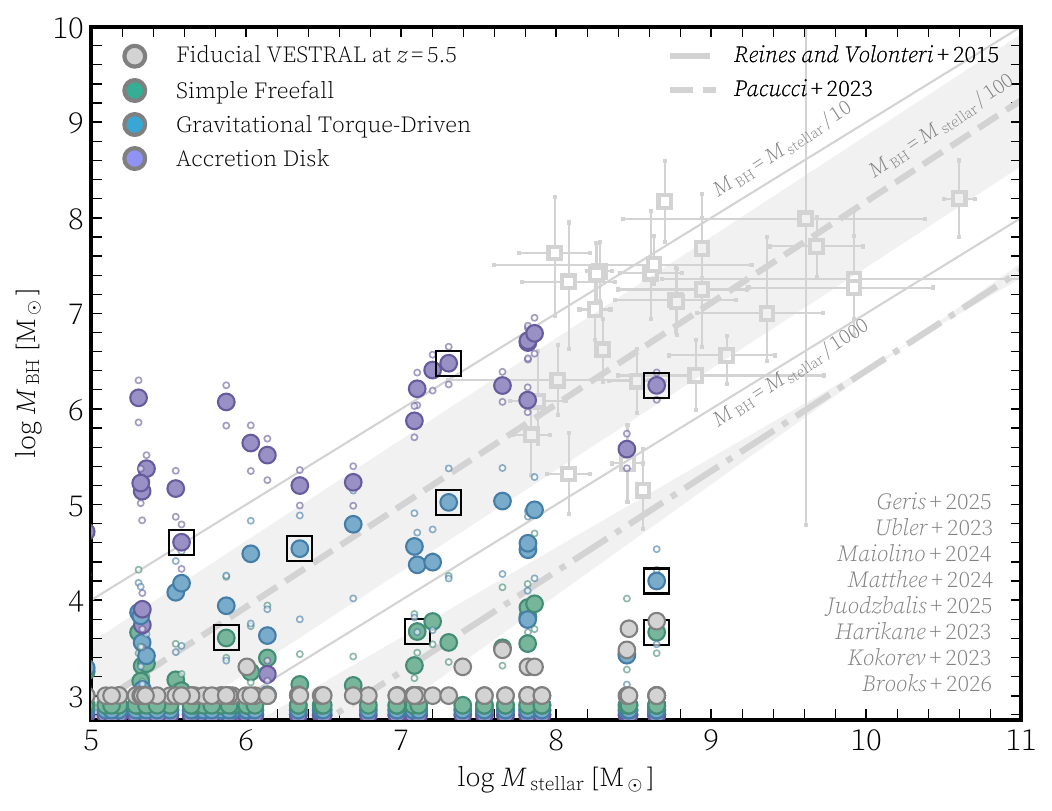}
    \caption{\textbf{\textit{The $M_\mathrm{BH}-M_\mathrm{stellar}$ relation at $z \approx 5.5$ across accretion formulas ``beyond'' Bondi.}} We compare the fiducial VESTRAL results \textit{(gray dots)} with black hole masses obtained through simple freefall (\textit{green}; see Section~\ref{subsec:freefall}), gravitational torque-driven (\textit{blue}; see Section~\ref{subsec:torque}), and the accretion disk models (\textit{purple}; see Section~\ref{subsec:disk}), all limited to 10 $\dot{M}_\mathrm{Edd}$. To represent the range of possible growth in each model, we additionally show lower and upper bounds from varying its free parameters, as per Section~\ref{sec:models} \textit{(open circles)}. These models can lead to significant black hole growth to $M_\mathrm{BH} \sim 10^{5 - 7} \; \mathrm{M}_\odot$, in the ballpark of observational inferences (background, \textit{gray squares}). Finally, we highlight cases of black holes whose accretion histories we explore in more detail in Figure~\ref{fig:beyond-Mdot} (\textit{boxed}). The black holes which do not grow significantly under these prescriptions are placed along the bottom of the $y$-axis.}
    \label{fig:beyond-bondi}
\end{figure*}

\subsection{Relative velocities hamper accretion}
\label{results:velocity}

Several black holes are able to grow from $M_\mathrm{seed} = 10^{3} \: \mathrm{M}_\odot$ to $\mathrm{M}_\mathrm{BH} \gtrsim 10^{4} \: \mathrm{M}_\odot$ by removing the relative velocity $v_\mathrm{rel}$ from Equation~\ref{eq:1-BHL}. This suggests that the motions of either the gas or black hole in turbulent, multiphase, high-z galaxies affects the ability of the black holes to grow, even if, also in this case, the behaviour is not universal. The gas surroundings some of the VESTRAL black holes are characterized by relatively laminar gas flows, suggesting that high relative velocities arise primarily from the motion of the black hole with respect to its host galaxy, rather than from internal gas motions. On the other hand, black holes that grow with this implementation exhibit relative velocities comparable to the control-sample average for most of their evolution, before increasing to $v_\mathrm{rel} \approx 10^{2.5} \; \mathrm{km \: s^{-1}}$ toward $z \sim 5$: see for instance the example of the right column of Figure~\ref{fig:Bondi-like_cases}. Here, streamlines reveal complex, multidirectional gas flows, suggesting that intrinsic ISM motions contribute substantially to the relative velocity.

The enhanced growth when $v_\mathrm{rel}$ is neglected therefore demonstrates that relative motion can limit accretion even when dense gas is available, while the different flow patterns point to distinct physical origins for this suppression. In particular, $v_\mathrm{rel}$ may reflect black hole motion, ISM turbulence driven by stellar feedback, or gas motions associated with cosmological accretion.

\subsection{Density, sound speed, and relative motion}

\begin{figure*}
    \centering
    \includegraphics[width=0.88\linewidth]{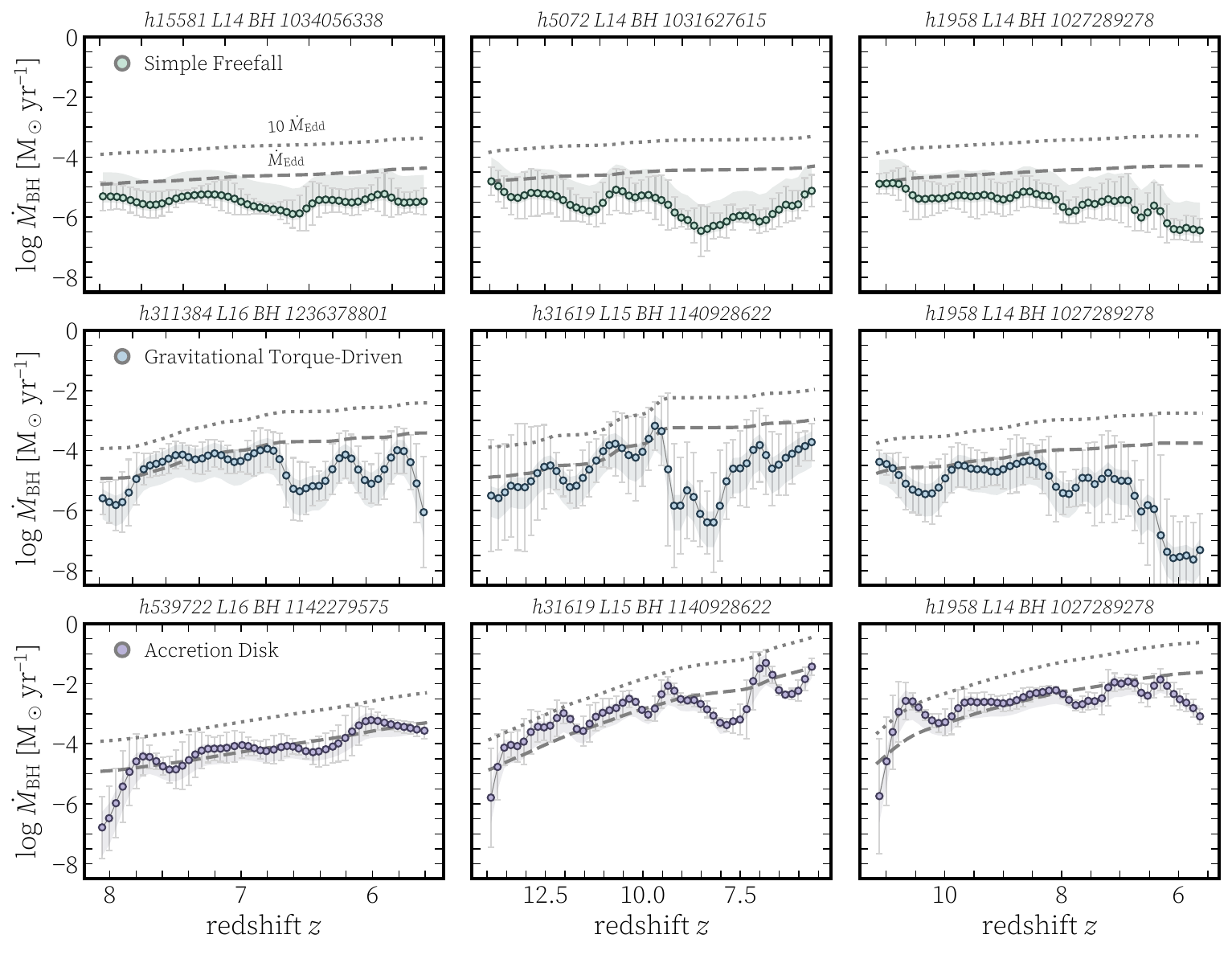}
    \caption{\textbf{\textit{Evolution of the accretion rate in the ``beyond'' Bondi models for various VESTRAL black holes in post-processing.}} We compare the accretion rates obtained with simple freefall (\textit{first row}; see Section~\ref{subsec:freefall}), gravitational torques (\textit{second row}; see Section~\ref{subsec:torque}), and the accretion disk model (\textit{third row}; see Section~\ref{subsec:disk}) for a set of three example black holes each, limited to $10 \: \dot{M}_\mathrm{Edd}$. The evolution is shown by circles as a moving average over $\sim$5 Myr, where errorbars indicate the standard deviation within each time window. We denote the Eddington limit \textit{(dashed gray line)} as well as 10 $\dot{M}_\mathrm{Edd}$ \textit{(dotted gray line)}. To represent the range of possible growth in each model, we additionally show \textit{(shaded regions)} lower and upper bounds from varying its free parameters. Of the three prescriptions, simple freefall produces the lowest accretion rates, with relatively little time spent above the Eddington limit, while the torque-driven and accretion disk models produce longer super-Eddington phases. }
    \label{fig:beyond-Mdot}
\end{figure*}

But which gas properties---among local gas density $n$, sound speed $c_s$, and relative velocity $v_\mathrm{rel}$---most strongly regulated black hole growth? Figure~\ref{fig:bondi-hists} compares the sample-wide distributions of $n$, $c_s$, and $v_\mathrm{rel}$ across time. It focuses on the innermost 10 pc around each black hole to highlight the local gas conditions most relevant to accretion in the fiducial VESTRAL implementation.

Black holes pinned to galaxy centres reside in denser environments. However, they also experience higher relative velocities (\textit{orange} versus \textit{gray}), and at the population level, this suppresses universally higher growth. When we instead neglect the relative velocity term, black holes can begin to accrete in these otherwise prohibitive environments (\textit{green} versus \textit{gray}). In all cases, black holes sample a broad range of sound speeds, spanning $c_s \sim 1 - 10^3 \; \mathrm{km \: s}^{-1}$, with small differences primarily at the distribution tails. As local $c_s$ varies, this will influence accretion, depending on when they occur and whether they coincide with periods of enhanced gas density or reduced relative velocity. Thus, the impact of sound speed on black hole growth may depend less on the overall distribution of values than on the timing of these conditions relative to the availability and kinematics of the gas. The density, sound speed, and relative velocity jointly determine the instantaneous accretion rate, such that sustained growth depends on how these conditions evolve together. Our results therefore suggest that accurately modelling black hole growth requires a realistic accounting for both the evolving gas supply as well as the kinematics of the black hole–ISM system. 

\section{Results: Pathways for Growth Beyond Bondi} \label{sec:beyond_bondi}

The Bondi model neglects key aspects of accretion physics, including angular momentum, the complex flows of the ISM, and small-scale accretion disks. We now turn to more complex models of black hole accretion ``beyond'' Bondi following Section~\ref{sec:models}. 

Figure~\ref{fig:beyond-bondi} presents the $M_\mathrm{BH} - M_\mathrm{stellar}$ relation for this set of models, all run in post-processing. We contrast freefall (\textit{green}), gravitational torque-driven (\textit{blue}), and accretion disk (\textit{purple}) approaches. In each case, we show the resulting black hole mass at \textit{z} $=5.5$ as a function of the galaxy stellar mass (large coloured circles). Additionally, smaller open circles denote outcomes by varying the free parameters of each model, for the ranges quoted in Section~\ref{sec:models}. Overall, all of these models lead to significantly more growth than Bondi-like prescriptions, and massive black holes can reach up to $\sim 10^7 \: \mathrm{M}_\odot$ in galaxies only as massive as $M_{\rm stellar} \lesssim 10^{8.5} \: \mathrm{M}_\odot$ by \textit{z} $=5.5$. We emphasize that all models presented in this Section are applied in post-processing and therefore do not capture the back-reaction of black hole accretion and feedback on the gas supply and host galaxies. Therefore, the resulting black hole masses indicate which accretion pathways could allow fast growth, rather than predicting the outcome of simulations that self-consistently adopt these prescriptions.

\begin{figure*}
    \centering
    \hspace{6em}
    \includegraphics[width=0.9\linewidth]{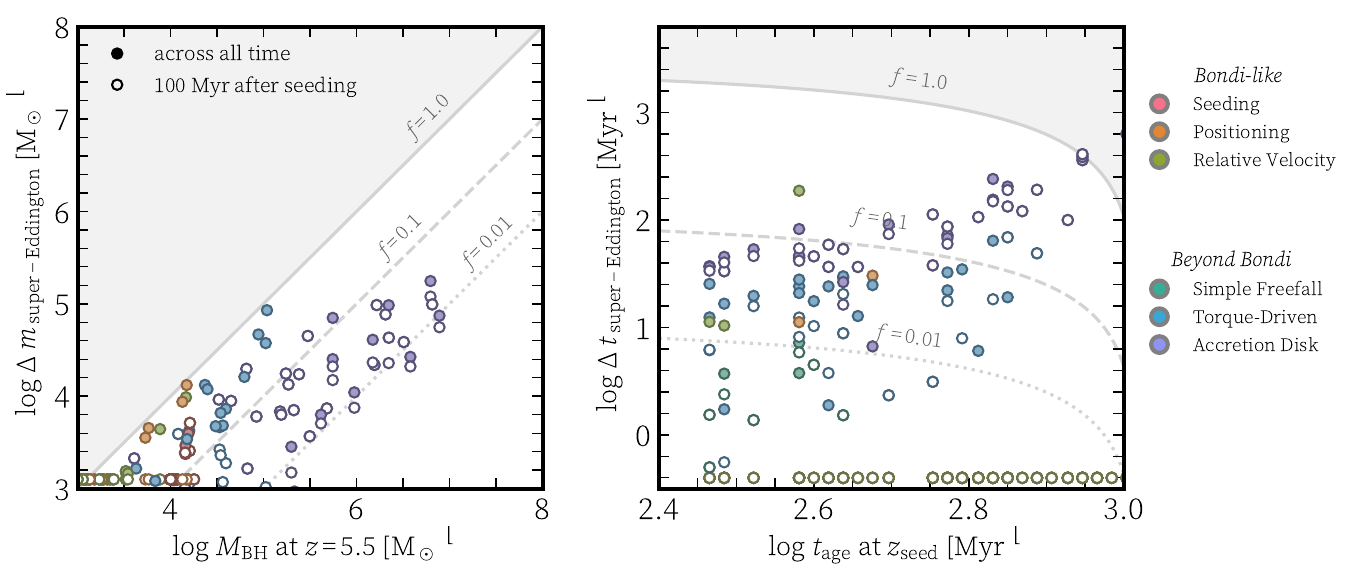}
    \caption{\textbf{\textit{Fraction of mass accreted and time spent above the Eddington limit in different post-processing models.}} The left panel shows the mass accreted at $\dot{M}_\mathrm{BH} > \dot{M}_\mathrm{Edd}$ versus the final black holes mass at $z = 5.5$. The right panel shows the time spent in these super-Eddington phases versus the age of the Universe when the black hole was seeded. Both quantities are measured over the entire evolution of the black holes (\textit{closed circles}) as well as in the first 100 Myr after seeding (\textit{open circles}). We compare the ``Bondi-like'' and ``beyond-Bondi'' models presented in Figures~\ref{fig:bondi-like} and \ref{fig:beyond-bondi}. For reference, the gray lines mark where the fraction $f$ of $\Delta m$ accreted or $\Delta t$ spent at super-Eddington accretion rates is equal to 1\% (\textit{dotted}), 10\% (\textit{dashed}), and 100\% (\textit{solid}). If $\Delta m$ or $\Delta t$ at super-Eddington is negligibly low, then we place it at the bottom of the $y$-axis. The majority of Bondi-like models, as well as the simple free-fall prescription, exhibit low fractions in both measures, although some individual cases still show appreciable super-Eddington accretion. In contrast, the gravitational torque model and, particularly, the accretion disk model more frequently produce substantial super-Eddington phases.}
    \label{fig:super_Edd}
\end{figure*}

In particular, the freefall prescription (\textit{green}; Section~\ref{subsec:freefall}) leads to some black hole growth, albeit not universal. This indicates that the amount of gas available for accretion, together with the assumed accreted fraction, may play an important role in setting the resulting black hole masses, and yet the exact values of the free parameters are of paramount importance. Accounting for gas angular momentum introduces an additional physical mechanism for regulating accretion: the gravitational torque-based prescription (\textit{blue}; see also Section~\ref{subsec:torque}) brings the black hole masses to $M_\mathrm{BH} \sim 10^{4} - 10^{5} \: \mathrm{M}_\odot$. Finally, the accretion disk prescription (\textit{purple}; see also Section~\ref{subsec:disk}) accounts for transport on scales below those resolved by the simulations, following the gas after it reaches the accretion disk. This model produces the largest black holes, reaching $M_\mathrm{BH} \lesssim 10^7 \: \mathrm{M}_\odot$ by \textit{z} $=5.5$.

\subsection{From simple freefall to torque-driven growth}

The contrast between the three prescriptions demonstrates that the assumed pathway from resolved galactic gas to black hole accretion can fundamentally alter the black hole masses, even when the underlying galaxy simulations are unchanged. The sensitivity to the associated parameter choices is quantified by the range of $M_\mathrm{BH}$ obtained by \textit{z} $=5.5$ by varying the free parameters of each model (\textit{open circles} in Figure~\ref{fig:beyond-bondi}). Specifically, we vary $\varepsilon_\mathrm{ff}$ for the freefall model, $\varepsilon_\tau$ for the torque-driven model, $\varepsilon_\mathrm{acc}$ for the accretion disk model. For the freefall mode, increasing our fiducial $\varepsilon_\mathrm{ff} = 0.01$ to $0.05$ leads to a substantial increase in the resulting black hole masses. The resulting black hole masses become comparable to the torque-driven model when the accreted fraction reaches $\varepsilon_\mathrm{ff} = 0.1$, and even exceed them at $\varepsilon_\mathrm{ff} = 0.5$ (tested but not shown for brevity). This behaviour is expected: in the torque-driven model, angular momentum transport and the associated torques regulate and inhibit accretion, whereas the free-fall prescription effectively allows a fraction of the available gas to be accreted without accounting for these effects.

\subsection{The accretion disk model and super-Eddington growth}

Figure~\ref{fig:beyond-Mdot} compares the accretion histories of three black holes for each model, randomly chosen as representative cases of the growth in each model. For reference, we also label these cases in the $M_\mathrm{BH} - M_\mathrm{stellar}$ relations in Figure~\ref{fig:beyond-bondi}. Of the three prescriptions, simple freefall (\textit{first row}) produces the lowest accretion rates for our chosen efficiency parameters, with relatively less time spent above the Eddington limit, while the torque-driven (\textit{second row}) and accretion disk (\textit{third row}) models produce longer super-Eddington phases. In the freefall approach, super-Eddington phases occur primarily at early times, shortly after seeding, and do not usually reoccur later. By contrast, both the torque-driven and accretion disk models exhibit super-Eddington accretion at multiple stages throughout their evolution.

To quantify the importance of super-Eddington accretion for black hole growth, we examine both the fraction of time black holes spend accreting above the Eddington limit and the fraction of their final mass at \textit{z} = 5.5 acquired during these phases in Figure~\ref{fig:super_Edd}. The left panel shows the mass $\Delta m$ accreted above the Eddington limit as a function of the final \textit{z} $=5.5$ black hole mass, while the right panel shows the time spent $\Delta t$ in super-Eddington phases as a function of the age of the Universe at seeding. The Bondi-like models and the simple freefall prescription generally show low fractions in both measures, and are at the lower limits of $\Delta m$ and $\Delta t$, indicating that super-Eddington accretion makes a relatively minor contribution to black hole growth in most of these cases. In contrast, high fractions of both time spent and mass gained during super-Eddington phases are more prevalent in the gravitational torque and accretion disk models, with the latter showing the strongest overall tendency. Thus, the differences between the prescriptions are reflected not only in the magnitude of super-Eddington contributions in individual systems, but also in how frequently they occur across the black hole population.

Interestingly, the differences between models are already apparent during the first 100 Myr after seeding (\textit{open circles} in Figure~\ref{fig:super_Edd}), with the gravitational torque and accretion disk prescriptions allowing substantially more super-Eddington activity than the Bondi-like models. These early episodes account for a high fraction of the total super-Eddington accretion in more of the black holes' lifetimes, highlighting the importance of the initial growth phase. This is particularly relevant because black holes are seeded in high-density environments, where the availability of large gas reservoirs can potentially support rapid initial growth.

The ability of these models to sustain high accretion rates in such environments could therefore allow black holes to build up a significant fraction of their mass shortly after seeding \citep{Pacucci_2015}. In this way, early super-Eddington growth could help alleviate the challenge of forming massive black holes within the limited time available at high redshift \citep{Salvaterra_2012, Inayoshi_2020}. However, this early phase is also when feedback is expected to matter most: simulations that evolve accretion self-consistently find that super-Eddington growth after seeding stalls once the local gas is depleted \citep{Zana_2026} or is suppressed by AGN feedback \citep{Caleno_2026}. Thus, the adopted accretion prescription can influence not only the overall contribution of super-Eddington episodes, but also when they occur.

\subsection{Stars can contribute to growth in the first billion years}
\label{results:TDEs}

\begin{figure}
    \centering
    \includegraphics[width=0.95\linewidth]{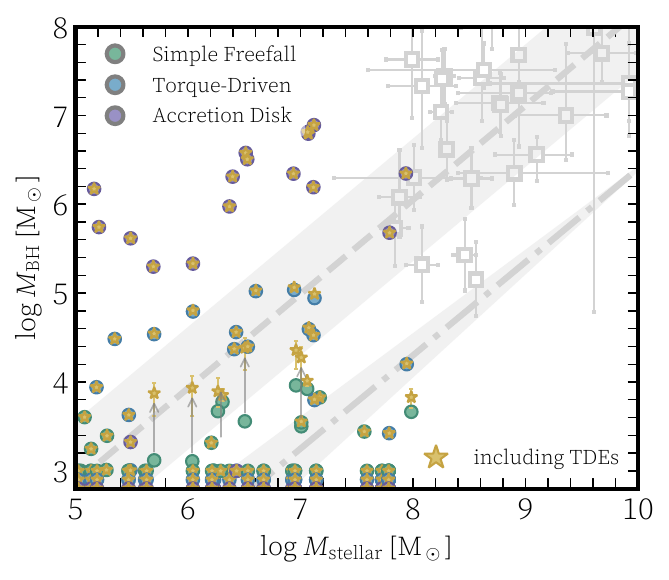}
    \caption{\textbf{\textit{Contribution of tidal disruption events to black hole masses.}} We compare the BH masses including stellar accretion from tidal disruption events, $M_{\rm BH, \: TDE}$, to that in the corresponding simulations without TDE accretion, $M_{\rm BH, \: no \: TDE}$, as a function of host stellar mass, $M_{\rm stellar}=10^5-10^9 \: \mathrm{M}_\odot$. Circles indicate the final black hole masses without TDE accretion, while stars indicate the corresponding masses including TDE accretion for systems where the TDE contribution is significant; arrows connect the two values. TDE accretion can contribute an additional $\sim 10^2-10^4 \:\mathrm{M}_\odot$ to black hole growth, with the largest contributions found in simple freefall (\textit{green}), compared to the torque-driven (\textit{blue}) and accretion-disk (\textit{purple}) prescriptions. We show lower and upper bounds from varying the free parameter of the TDE model in the range $\varepsilon_\mathrm{td} = 0.1-1$, around the fiducial value of $\varepsilon_\mathrm{td} = 0.5$ \textit{(yellow errorbars)}.}
    \label{fig:tde-effect}
\end{figure}

Finally, we consider the potential impact of stellar tidal disruption events as an additional channel for black hole growth. Beyond gas accretion, TDEs can provide an additional, intermittent contribution to black hole growth. While their instantaneous contribution is generally small, their cumulative effect still contributes to the final black hole masses by \textit{z} $=5.5$.

Figure~\ref{fig:tde-effect} illustrates this contribution, focusing on the black holes with $M_\mathrm{BH} \leq 10^{6} \: \mathrm{M}_\odot$ between $M_\mathrm{stellar} \leq 10^{5 - 9} \: \mathrm{M}_\odot$ at \textit{z} = 5.5. For systems in which the TDE contribution is significant, we additionally show the final black hole mass including TDE accretion (\textit{stars}), with arrows connecting the original black hole mass to its TDE-enhanced value. These only occur in the simple freefall method, as the TDEs contribute an additional $\sim 10^2 - 10^4\,\mathrm{M}_\odot$ in the cases with the largest increases, while their contributions are generally less pronounced in the torque-driven and accretion disk models. This is due to the lower black hole masses in the freefall model, such that the same stellar mass accretion produces a larger fractional increase. The impact of TDE accretion may be more modest in the torque-driven and accretion disk models, as these prescriptions are less directly dependent on $M_\mathrm{BH}$ itself.

This relatively modest contribution from TDEs to massive black hole growth is consistent with \citet{Pfister_2021}. This suggests that stellar disruptions may be particularly relevant during the early growth stages of relatively low-mass black holes, diminishing by masses of $M_\mathrm{BH} \geq 10^5\,\mathrm{M}_\odot$. Observations have identified candidate TDEs at $z \sim 5$, showing that stellar disruptions at these epochs are detectable \citep{Karmen_2025}. At the same time, TDE contributions to black hole growth are likely sensitive to host galaxy properties and the existence of dense nuclear star clusters \citep{Chowdhury_2026}, a topic for future work in VESTRAL (see also \textcolor{blue}{Pillepich et al. in prep}). For instance, when black holes form and evolve within dense star clusters, TDEs can dominate the early growth of $10^3$--$10^4\,\mathrm{M}_\odot$ seeds \citep{Zhou_2026_ACORN}.
\section{Discussion: When do black holes grow?} 
\label{sec:discussion}

\begin{figure*}
    \centering
    \includegraphics[width=\linewidth]{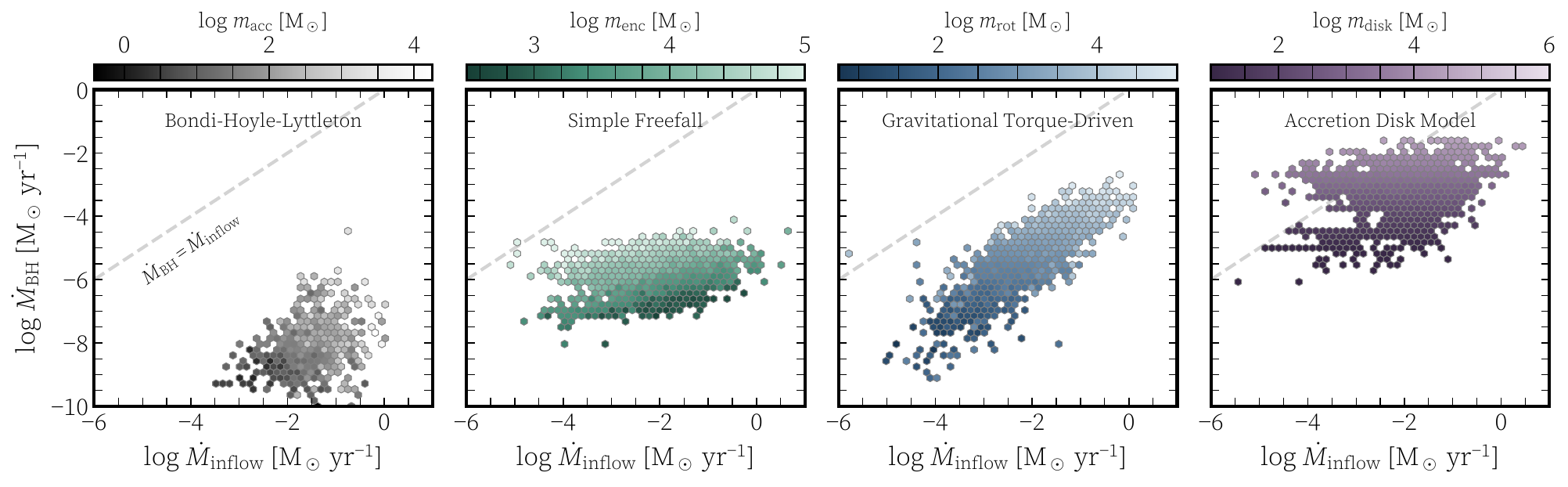}
    \caption{\textbf{\textit{The connection between large-scale gas supply and the black hole accretion rate across models.}} We show the accretion rate $\dot{M}_\mathrm{BH}$ as a function of the gas mass inflow rate, $\dot{M}_\mathrm{inflow}$, measured through a thin shell at 100 pc from the black hole. The sample includes all black holes in VESTRAL, stacked across all simulation snapshots. Points are coloured by the gas property that characterizes the available fuel supply and is most relevant to each accretion prescription: the gas mass within SMBH neighbour kernel pc, for Bondi–Hoyle–Lyttleton accretion (\textit{first panel}); the enclosed gas mass for simple free-fall accretion (\textit{second}); the fraction of co-rotating material for gravitational torque-driven accretion (\textit{third}); and the disk mass for the accretion disk model (\textit{fourth}). This comparison relates how each prescription relates the gas supply to the black hole accretion rate through different methods of transport.}
    \label{fig:gas_supply}
\end{figure*}

\begin{figure*}
    \centering
    \includegraphics[width=\linewidth]{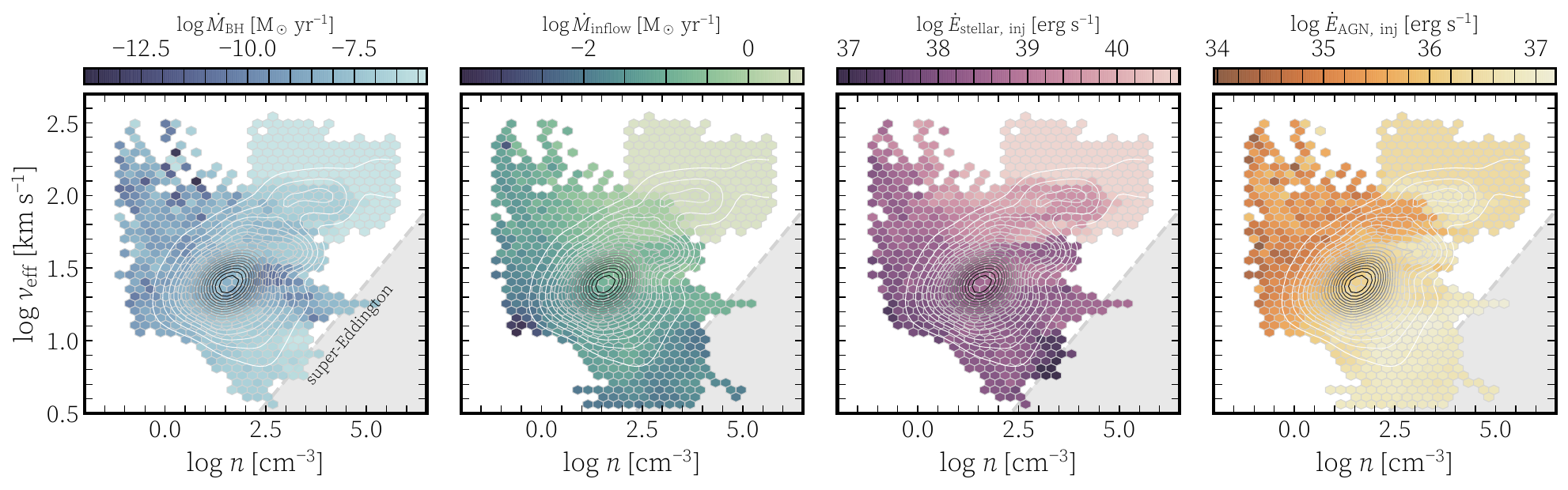}
    \caption{\textbf{\textit{Phase space of gas properties near VESTRAL black holes, and the corresponding accretion and galactic processes that relate to it.}} We show the distribution of effective gas velocity $v_\mathrm{eff}^2 = c_\mathrm{s}^2 + v_\mathrm{rel}^2$ versus gas density $n_\mathrm{gas}$ for all gas within 10 pc of the $z = 5.5$ VESTRAL black holes in our sample, stacked across objects and snapshots. The four panels are coloured by different quantities that may influence these local conditions and, in turn, black hole growth: the fiducial Bondi-Hoyle-Lyttleton accretion rate (\textit{first}), the cosmological gas inflow rate (\textit{second}), the energy injection rate from nearby stellar feedback (\textit{third}), and the energy injection rate from thermal-mode black hole feedback (\textit{fourth}). We also indicate the analytical Eddington limit for a $M_\mathrm{BH} = 10^{3} \: \mathrm{M}_\odot$ black hole in this phase space. This provides a reference for the gas conditions required to reach Eddington-limited accretion.}
    \label{fig:phase_diagram}
\end{figure*}

\begin{figure*}
    \centering
    \hspace{10pt}
    \includegraphics[width=0.8\linewidth]{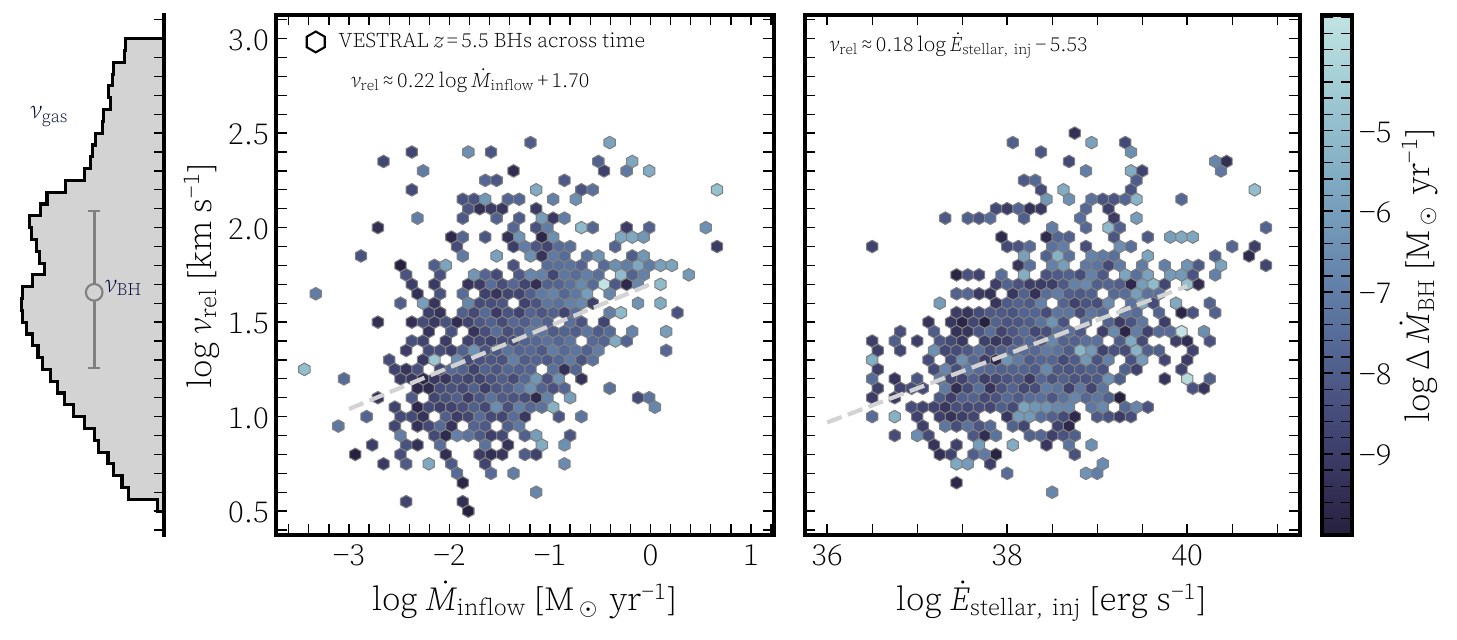}
    \caption{\textbf{\textit{The origin of the gas--black hole relative velocity and its impact on Bondi-Hoyle-Lyttleton accretion.}} For all of the $z = 5.5$ VESTRAL black holes, we show the kernel-weighted average relative velocity of the surrounding gas as a function of the mass inflow rate at 100~pc \textit{(left)} and the energy injection rate from nearby supernovae \textit{(right)} across all simulation snapshots. Each hexbin is coloured according to the mean difference in the Bondi accretion rate when $v_\mathrm{rel}$ is included versus not. Higher mass inflow and supernova energy injection rates are associated with larger relative velocities and hence larger reductions in the Bondi--Hoyle--Lyttleton accretion rate. For reference, we show the power-law best-fit relations between $v_\mathrm{rel}$ and $\dot{M}_\mathrm{inflow}$, and between $v_\mathrm{rel}$ and $\dot{E}_\mathrm{stellar, \: inj}$ (\textit{dashed lines}), with the corresponding fit equations labelled in each panel. In addition, the increase in relative velocity is driven primarily by gas motion rather than black hole motion, as the range of $v_{\rm gas}$ is substantially larger than that of $v_{\rm BH}$ \textit{(side histogram)}.}
    \label{fig:v_rel-cause}
\end{figure*}

We have shown that while Bondi-like accretion leads to limited black hole growth in the high-redshift VESTRAL simulations in Section~\ref{sec:bondi}, certain beyond-Bondi models provide alternative accretion pathways that lead to substantially greater growth with a resolved interstellar medium with Section~\ref{sec:beyond_bondi}. The question we now want to explore is why these alternative accretion models seem better suited to growing black holes in a multiphase ISM than Bondi-like accretion, and what distinguishes them.

\subsection{Connecting the gas supply to black hole accretion}

An overarching challenge in black hole accretion is connecting gas inflows on kiloparsec scales to accretion on sub-parsec scales. The Bondi–Hoyle–Lyttleton prescription \citep{Bondi_1952, Bondi_Hoyle_1944, Hoyle_Lyttleton_1939} estimates accretion from local gas properties, without explicitly accounting for the larger-scale processes that govern the supply of gas to the black hole. In a resolved, multiphase ISM, this distinction may be particularly important: gas inflows do not necessarily produce the high local densities and low relative velocities needed for efficient accretion. 

The gravitational torque-driven model is instead designed to estimate gas inflow based on galaxy structure, accounting for angular momentum transport on larger scales \citep{Angles-Alcazar_2017}. Our implementation makes the relevant measurements on somewhat smaller scales, within the fiducial aperture $R$ as defined by Equation \ref{eq:hsml}. Meanwhile, the accretion disk model addresses a different aspect of the problem by allowing gas to accumulate in a nuclear reservoir before being accreted onto the black hole \citep{Shakura_1973, Wellons_2023, Weinberger_2025}. Unlike the simple freefall prescription, which directly links gas inflow to black hole accretion, the disk model additionally introduces a time delay that allows accretion to continue after the instantaneous gas supply declines. Both models therefore account for aspects of black hole fuelling that are not captured by local gas properties alone. To demonstrate how the treatment of gas transport translates from gas supply to black hole accretion, Figure~\ref{fig:gas_supply} shows the accretion rate $\dot{M}_\mathrm{BH}$ versus the gas mass inflow rate $\dot{M}_\mathrm{inflow}$, measured through a thin shell at 100 pc from the black hole. The sample includes all black holes in VESTRAL, stacked across all simulation snapshots. The data are colour-coded according to the local gas property most directly associated with the gas supply in each accretion prescription.

For Bondi–Hoyle–Lyttleton (\textit{first panel}) accretion, we show the gas mass $m_\mathrm{acc}$ within the SMBH neighbour kernel. Meanwhile, the gas supply is encapsulated in the gas mass $m_\mathrm{enc}$ for simple freefall (\textit{second}), the mass of co-rotating material $m_\mathrm{rot}$ for gravitational torque-driven accretion (\textit{third}) and the disk mass $m_\mathrm{disk}$ for the accretion disk model (\textit{fourth}) enclosed within the SMBH neighbour kernel. Despite inflow rates spanning $\dot{M}_\mathrm{inflow} \approx 10^{-4} - 10^{2}\:\mathrm{M}_\odot\: \mathrm{yr}^{-1}$, Bondi accretion remains inefficient, with rates as low as $\dot{M}_\mathrm{BH} \lesssim 10^{-10}\,\mathrm{M}_\odot \: \mathrm{yr}^{-1}$. This illustrates a key issue in a resolved, multiphase ISM: even substantial inflows at 100 pc do not guarantee high gas densities within the much smaller accretion region. Simple freefall produces somewhat higher rates, reaching $\dot{M}_\mathrm{BH} \approx 10^{-4}\:\mathrm{M}_\odot\:\mathrm{yr}^{-1}$. Meanwhile, the torque-driven model shows a clearer correlation between inflow and accretion, with rates reaching $\dot{M}_\mathrm{BH} \approx 10^{-2}\,\mathrm{M}_\odot\,\mathrm{yr}^{-1}$. The accretion disk model reaches the highest rates, up to $\dot{M}_\mathrm{BH} \approx 1\,\mathrm{M}_\odot\,\mathrm{yr}^{-1}$. These differences may explain why the torque-driven and accretion disk prescriptions produce more black hole growth than Bondi accretion, but they operate at different scales and make different assumptions about how gas is transported to the black hole.

The differences between these prescriptions reflect the distinct physical ingredients introduced at each stage of the accretion modelling. Rather than being sensitive to local gas properties near the black hole, the alternative prescriptions depend in different ways on the available gas mass. In the accretion disk model, $m_\mathrm{BH, \: disk}$ (fourth panel of Figure~\ref{fig:gas_supply}) represents an accumulated gas reservoir rather than the instantaneous gas mass enclosed $m_\mathrm{enc}$ (second panel). The accretion rates reflect not only the available gas supply but also the assumed efficiency and timescale of its transport to the black hole. We emphasize that the accretion disk prescription adopted in this work is relatively simple, accounting only for the mass reservoir of the disk and the associated time delay. For comparison, \citet{Shin_2025} implement a more detailed disk model \citep{Fiacconi_2018} in high-resolution, idealized simulations that explicitly account for angular momentum transport---leading to less black hole growth than the standard Bondi model, in contrast to our results. These distinctions are important when interpreting the resulting black hole growth.

\subsection{The influence of the environment and stellar feedback}

The Bondi rate depends not only on the local gas density, but also on the sound speed and the relative velocity between the black hole and the surrounding gas. Both quantities can be influenced by stellar feedback, which drives gas motions and heats the surrounding ISM. Thus, even where gas is available in the vicinity of a black hole, feedback may further suppress Bondi accretion by increasing the effective velocity of the gas relative to the black hole, as suggested by other theoretical studies \citep{Dubois_2015, Habouzit_2017, Prieto_2017, Trebitsch_2018}.

These relative velocities may arise from several processes, including stellar feedback \citep[see][for VESTRAL]{Smith_2026b, Saha_2026} which drives gas motions within the ISM, feedback from the black holes themselves, and inflows from the surrounding environment. The latter may be associated with mergers, which can induce bulk gas motions and displace the black hole from the galactic potential minimum, further increasing its relative velocity with respect to the surrounding gas.

Figure~\ref{fig:v_rel-cause} explores the origins of these relative velocities by showing their correlations with the mass inflow rate $\dot{M}_\mathrm{inflow}$ at 100 pc (\textit{left}) and the energy injection rate from supernovae within the same aperture (\textit{right}). The bins are colored by the change in the black hole accretion rate $\dot{M}_\mathrm{BH}$ upon including $v_\mathrm{rel}$ in the Bondi-Hoyle-Lyttleton formula. To assess whether gas motions or black hole motions contribute more to their relative velocity, we also measure the velocity of the gas $v_\mathrm{gas}$ and that of the black hole $v_\mathrm{BH}$ relative to the galaxy center. The corresponding distributions are shown in the time-weighted histograms on the side of Figure~\ref{fig:v_rel-cause}.

We find that higher gas inflow rates and greater energy injection rates from nearby supernovae are both associated with larger mass-weighted mean relative velocities, leading to lower accretion rates. Specifically, an approximate increase from $\dot{M}_\mathrm{inflow} = 10^{-3}$ to $1 \: \mathrm{M}_\odot \: \mathrm{yr}^{-1}$ and from $\dot{E}_\mathrm{stellar, \: inj} = 10^{36}$ to $10^{40} \: \mathrm{erg \: \mathrm{s}^{-1}}$ can lead to an increase from $v_\mathrm{rel} = 10$ to $100 \: \mathrm{km \: s}^{-1}$, as indicated in the power-law fits (\textit{dashed lines}). These trends suggest that both environmental inflows and stellar feedback contribute to the gas motions surrounding the black holes, potentially increasing the effective velocity entering the Bondi rate. The histograms show that the range of gas velocities $v_\mathrm{gas}$ is substantially larger than that of black hole velocities $v_\mathrm{BH}$ relative to the galaxy, indicating that $v_\mathrm{rel}$ is driven primarily by gas motion rather than black hole displacement. These results support stellar feedback as a mechanism for suppressing SMBH growth \citep[see also][]{Sivasankaran_2022,Partmann_2025, Petersson_2025}.

Stellar feedback and cosmological gas inflows may also influence the accretion rates in the ``beyond'' Bondi models by altering the gas available for accretion. However, these prescriptions are less sensitive to feedback-driven changes in the local sound speed and relative velocity, as their accretion rates do not explicitly depend on these quantities. This could partly explain why they produce more massive black hole growth than Bondi.

\subsection{Black hole feedback and the limits of post-processing}
\label{sec:limitations}

Summarizing the physical conditions relevant for Bondi accretion, Figure~\ref{fig:phase_diagram} shows the distribution of effective gas velocity $v_\mathrm{eff}^2 = c_\mathrm{s}^2 + v_\mathrm{rel}^2$ versus gas density $n_\mathrm{gas}$ for all gas near VESTRAL black holes in our sample. The four panels are coloured by different quantities that may influence these local conditions and, in turn, black hole growth: the fiducial Bondi-Hoyle-Lyttleton accretion rate (\textit{first}), the cosmological gas inflow rate (\textit{second}), the energy injection rate from nearby stellar feedback (\textit{third}), and the energy injection rate from thermal mode black hole feedback (\textit{fourth}). We also indicate an analytical line at which $v_\mathrm{eff}$ and $n_\mathrm{gas}$ correspond to a Bondi-Hoyle-Lyttleton rate equal to the Eddington limit for a $M_\mathrm{BH} = 10^{3} \: \mathrm{M}_\odot$ black hole. This provides a reference for the gas conditions required to achieve super-Eddington accretion, highlighting that the local environments around VESTRAL black holes generally fall short of the conditions necessary.

The phase diagram also reveals considerable structure, with distinct regions associated with different levels of environmental gas inflow and energy injection from stellar and black hole feedback. The latter may be particularly important for regulating black hole growth. For the fiducial Bondi population, the thermal energy injected by AGN feedback is several orders of magnitude lower than that injected by nearby supernovae, despite being deposited much closer to the black hole. This is expected given the relatively low accretion rates in the simulations.

However, black hole feedback could become considerably more important in the beyond-Bondi models, which produce black holes with masses of $M_\mathrm{BH} \lesssim 10^{7} \: \mathrm{M}_\odot$. The energy injection rate from AGN feedback is $\dot{E}_\mathrm{AGN, \: inj} = \epsilon_r \epsilon_f \: \dot{M}_\mathrm{BH} \: c^2$ (see Section~\ref{subsubsec:feedback}). As shown in Figure~\ref{fig:feedback}, the predicted thermal energy injection rates from the massive black holes in these models reach $\gtrsim 10^{42}-10^{43} \: \mathrm{erg \: s^{-1}}$, exceeding the typical stellar feedback energy injection rates of $\sim 10^{38}- 10^{39} \: \mathrm{erg \: s^{-1}}$ (fourth panel of Figure~\ref{fig:phase_diagram}), which are already capable of driving gas outflows in the simulations. At these black hole masses, the associated AGN energy injection could therefore substantially heat and redistribute the surrounding gas, unavoidably altering the gas supply available for further accretion. In this sense, the growth predicted by the beyond-Bondi models may be largely overestimated, as our post-processing approach does not capture the self-regulation of black hole growth through AGN feedback \citep{McAlpine_2018}.

The interplay between stellar feedback, cosmological gas inflows, and black hole feedback introduces additional complexity that cannot be captured self-consistently with our post-processing approach. Even though our analysis identifies several physical processes that may contribute to the suppression of Bondi accretion, it cannot establish their relative importance or account for how changes in black hole growth in turn affect the surrounding ISM. Moreover, once the BHs grow beyond the masses predicted by the Bondi models, their increased masses could change their trajectories, leading them to experience different gas environments or sink more rapidly towards the galaxy center. Determining which of these processes ultimately regulates black hole growth, and how their effects differ between accretion prescriptions, will require re-simulations in which black hole accretion and feedback are evolved together.

Such re-simulations are essential because the outcome of a given accretion prescription depends strongly on its implementation. Indeed, the Bondi prescription that fails to grow black holes here can drive rapid growth in lower-resolution simulations with boosted accretion \citep[e.g.][]{Ni_2022, Koudmani_2026}, while an $\alpha$-disc model evolved on-the-fly can yield even less growth than Bondi \citep{Shin_2025}, in contrast to our post-processed accretion disk model. On-the-fly comparisons further show that the relative performance of Bondi and free-fall prescriptions depends on seed mass, environment, and feedback \citep{Kho_2026}, and that efficient accretion can reshape the host galaxy \citep{Ortame_2026}, once coupled to AGN feedback.

\section{Conclusion} \label{sec:conclusions}

\begin{figure}
    \centering
    \includegraphics[width=0.9\linewidth]{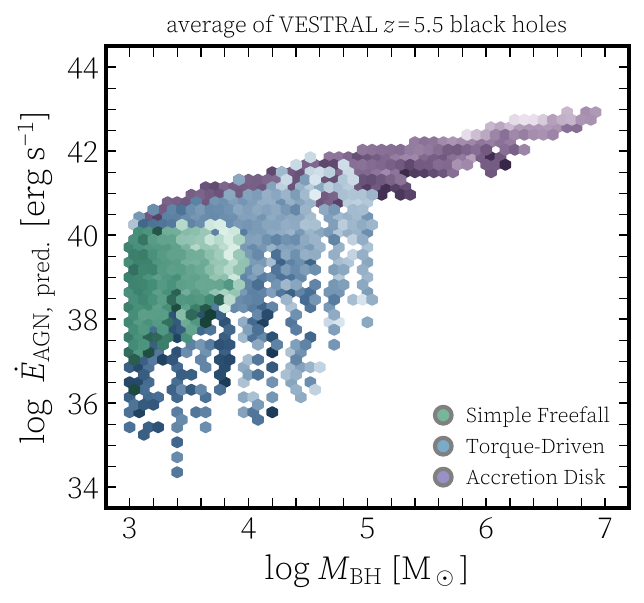}
    \caption{\textbf{\textit{Predicted energy injection rates from thermal AGN feedback,}} as a function of black hole mass stacked across snapshots and VESTRAL black holes from $z = 5.5$. We estimate the energy injection rate from the post-processed black hole accretion rates in the simple freefall (\textit{green}), gravitational torque-driven (\textit{blue}), and accretion disk (\textit{purple}). The predicted injection rates reach $\dot{E}_\mathrm{AGN} \sim 10^{38} - 10^{40}\,\mathrm{erg\,s^{-1}}$ in the freefall and torque-driven models, and up to $\dot{E}_\mathrm{AGN} \sim 10^{44}\,\mathrm{erg\,s^{-1}}$ in the accretion disk model. Although our post-processing approach does not capture the self-regulation of accretion by AGN feedback, these energy injection rates suggest that feedback could significantly heat or expel gas in the vicinity of the black hole, potentially reducing subsequent gas accretion.}
    \label{fig:feedback}
\end{figure}

Over the last decade, there has been substantial progress in simulating supermassive black holes in a cosmological context, using a range of subgrid models to capture the complex and uncertain physics of black hole growth. These include treatments of seeding, Bondi-like accretion, repositioning, and feedback, often calibrated to reproduce key observational constraints. However, accurately capturing the galactic environment is also essential, as gas supply and replenishment regulate the fuelling of black holes. This is particularly relevant towards higher redshifts, where galaxies are denser, clumpier, and more gas-rich.  

In this work we study the growth of massive black holes in VESTRAL (Figure~\ref{fig:first_view}), a new suite of cosmological zoom-in simulations of galaxies evolved to $z = 5.5$ that incorporate a model for the multiphase interstellar medium down to $T \sim 10$ K, a single-star treatment of stellar evolution and feedback, as well as black holes seeded at $M_\mathrm{seed} \sim 1000 \: \mathrm{M}_\odot$ that move freely within their hosts \citep{Nelson_2027a}. Overall, when adopting a fiducial Bondi-Hoyle-Lyttleton accretion model and assuming this seed mass, the growth of black holes at early times is limited in VESTRAL: most remain close to their seed mass. Furthermore, black holes have diverse orbits and kinematics, and therefore sample the time-varying, highly structured ISM of their host galaxies (Figure~\ref{fig:wandering}).  Of the black holes in our sample, only a few grow, through mergers (Figure~\ref{fig:seed_criteria}) rather than through gas accretion. 

We hence explore different gas accretion models for SMBH growth in post-processing using the outcome of VESTRAL for the properties of the resolved, multiphase gas environments around black holes. By construction, these models neglect mergers and the back-reaction of black hole accretion and feedback on the gas supply and on the host galaxies.  We first consider variations of ``Bondi-like'' models, that are summarized in Figure~\ref{fig:Bondi-like_cases}:

\begin{enumerate}
    \item \textbf{\textit{More massive seeds grow faster, but only rarely.}} Increasing the initial seed mass to $M_\mathrm{seed} = 10^{4} \: \mathrm{M}_\odot$ allows one black hole to grow to $M_\mathrm{BH} \sim10^{4-5} \: \mathrm{M}_\odot$ by $z = 5.5$.  However, even with more massive seeds, black hole growth remains limited, suggesting that the properties of the surrounding gas also play an important role in regulating Bondi accretion.
    \\
    \item \textbf{\textit{Black holes wander rather than sink to the galaxy centre.}} Repositioning the black hole enhances growth in a few cases, reaching $M_\mathrm{BH}\sim10^{4} \: \mathrm{M}_\odot$, but does not produce sustained growth across the population. The growing black holes spend more time in dense central gas  than the other wandering black holes in VESTRAL, and all reside in galaxies with high central stellar concentrations akin to nuclear star clusters.
    \\
    \item \textbf{\textit{Relative gas motions suppress Bondi accretion.}} Neglecting $v_\mathrm{rel}$ increases growth in a small subset of black holes, indicating that relative motion can limit accretion even when dense gas is available (see also Section~\ref{fig:bondi-hists}). This relative velocity may reflect both black hole motion and intrinsic ISM motions associated with stellar feedback, mergers, and cosmological accretion.
\end{enumerate}

None of these variations produces significant population-wide black hole growth. We therefore turn to, still in post-processing, ``beyond'' Bondi accretion models (Figures~\ref{fig:beyond-bondi} and \ref{fig:beyond-Mdot}). These prescriptions account, in different ways, for the gas supply, its angular momentum transport through an unresolved accretion disk, providing a family of possible growth outcomes.

\begin{enumerate}
    \item \textbf{\textit{The assumed accretion model strongly influences black hole growth.}} A simple freefall prescription with a minimal efficiency enhances growth relative to Bondi-like accretion, but not universally so. Accounting for angular momentum transport through gravitational torques produces black holes with masses up to $M_\mathrm{BH} \sim10^{5} \: \mathrm{M}_\odot$, while following gas transport through an unresolved accretion disk leads to the most massive black holes, reaching up to $M_\mathrm{BH} \sim 10^{7} \:\mathrm{M}_\odot$ by $z=5.5$. These outcomes depend on the adopted model efficiencies. \\

   \item \textit{\textbf{Prescriptions beyond the Bondi model promote early super-Eddington growth}}, with particularly important differences emerging during the first $100$ Myr after black hole seeding. During this early phase, the torque-driven and accretion disk models enable substantially more super-Eddington accretion than Bondi-like prescriptions, highlighting the importance of the adopted accretion pathway for the initial growth of black holes.  \\

    \item \textbf{\textit{Tidal disruption events provide an additional channel for early black hole growth.}} Accretion of disrupted stars contributes an additional $\sim 10^{2} - 10^{4}\,\mathrm{M}_\odot$ in the cases with the largest increases, with a proportionally greater impact in the simple free-fall model (Figure~\ref{fig:tde-effect}). However, their relative contribution is negligible once black holes exceed  $M_\mathrm{BH} \gtrsim 10^{5}\,\mathrm{M}_\odot$, as in the torque-driven and accretion disk cases.
\end{enumerate}

Our results highlight the challenges of growing SMBHs at high redshift, where even the availability of gas in a resolved, multiphase ISM does not necessarily translate into accretion onto the black hole (Figure~\ref{fig:gas_supply}). Our experiments suggest that accounting for angular momentum transport and accretion disk processes can open pathways to rapid, potentially super-Eddington growth that are not captured by Bondi prescriptions. At the same time, the resolved stellar feedback appears tightly coupled to black hole fuelling (Figure~\ref{fig:v_rel-cause}), and more energetic AGN feedback would likely have an even stronger impact (Figure~\ref{fig:phase_diagram} and ~\ref{fig:feedback}). Whether these pathways for rapid growth survive once accretion and feedback are evolved self-consistently is the key open question.

The emergence of high-resolution cosmological simulations presents an opportunity to address these uncertainties. As numerical models begin to capture the multiphase ISM, stellar feedback, and gas transport on progressively smaller scales, there is a growing need for improved subgrid accretion models that connect resolved galaxy environments to the unresolved physics of black hole accretion. The VESTRAL simulations provide a valuable testing ground for assessing the assumptions underlying existing prescriptions. Incorporating these accretion pathways self-consistently in future simulations, together with black hole feedback, will be important for determining which mechanisms can reproduce the SMBHs observed in the first billion years.

\section*{Data Availability}
Data directly related to the figures of this publication are available on request from SK. The data was analysed and visualized with \textsc{Python}, utilizing the \textsc{NumPy} \citep{harris2020array}, \textsc{SciPy} \citep{2020SciPy-NMeth}, and \textsc{Matplotlib} \citep{Hunter:2007} packages. Finally, this work makes extensive use of the NASA Astrophysics Data System and the arXiv.org e-Print archive. The simulations themselves will be publicly released in the future, with data and access structures similar to IllustrisTNG \citep{Nelson_2019}.

\section*{Acknowledgements}

SK acknowledges support from the National Science Foundation Graduate Research Fellowship NSF-DGE2631988. DN acknowledges funding from the German Research Foundation through an Emmy Noether Research Group NE 2441/1-1. This work is co-funded by the European Union ERC COSMIC-KEY 101087822 from AP. This work is supported by Germany’s Excellence Strategy EXC 2181/1-390900948 through the Heidelberg STRUCTURES Excellence Cluster. The simulations have been partly run on compute time awarded under the CosmoGASSISM project on the HoreKa and HoreKa 2 supercomputers at the National High-Performance Computing Center NHR@KIT, funded by the Ministry of Science, Research and the Arts Baden-Württemberg, by the Federal Ministry of Education and Research, and the state governments participating in the National High-Performance Computing (NHR) joint funding program (Project ID p0024779, PIs: Nelson/Smith). In addition, the authors acknowledge support by the High-Performance and Cloud Computing Group at the Zentrum für Datenverarbeitung of the University of Tübingen for funding under 455787709 bwForCluster BinAC 2. Additional analysis used the Vera, Raven, and Viper clusters of the Max Planck Computational Data Facility.

\bibliographystyle{mnras}
\bibliography{references}

\label{lastpage}
\end{document}